\PassOptionsToPackage{unicode}{hyperref}
\PassOptionsToPackage{hyphens}{url}
\PassOptionsToPackage{dvipsnames,svgnames,x11names}{xcolor}
\documentclass[12pt]{article}

\usepackage[table]{xcolor}
\usepackage{color}

\usepackage{pifont}
\newcommand{\cmark}{\cellcolor{green!25}\ding{51}}  % requires \usepackage{pifont}
\newcommand{\xmark}{\cellcolor{red!25}\ding{55}} %the colour requires \usepackage[table]{xcolor}

\usepackage{ulem}
\usepackage{float}
\usepackage{rotating}
\usepackage{multirow}
\usepackage{amsfonts}

\usepackage{xspace}
\usepackage{capt-of}
\usepackage{comment} %Text in the appendix that should be deleted

\newcommand{\we}{Walkinghood-Entropy\xspace}
\newcommand{\wes}{WkhE\xspace}
\newcommand{\wkh}{\text{Wkh}}
\newcommand{\wesEq}{\text{WkhE}}
\newcommand{\web}{Walkinghood-Entropy$_{\text{bnd}}$\xspace}
\newcommand{\wesb}{\text{WkhE}$^{\text{bnd}}$\xspace}
\newcommand{\wesbEq}{\text{WkhE}^{\text{bnd}}}

\usepackage[english]{babel}

\usepackage{amsmath,amssymb}
\usepackage{iftex}
\ifPDFTeX
  \usepackage[T1]{fontenc}
  \usepackage[utf8]{inputenc}
  \usepackage{textcomp} % provide euro and other symbols
\else % if luatex or xetex
  \usepackage{unicode-math}
  \defaultfontfeatures{Scale=MatchLowercase}
  \defaultfontfeatures[\rmfamily]{Ligatures=TeX,Scale=1}
\fi
\usepackage{lmodern}
\ifPDFTeX\else  
\fi
\IfFileExists{upquote.sty}{\usepackage{upquote}}{}
\IfFileExists{microtype.sty}{% use microtype if available
  \usepackage[]{microtype}
  \UseMicrotypeSet[protrusion]{basicmath} % disable protrusion for tt fonts
}{}
\makeatletter
\@ifundefined{KOMAClassName}{% if non-KOMA class
  \IfFileExists{parskip.sty}{%
    \usepackage{parskip}
  }{% else
    \setlength{\parindent}{0pt}
    \setlength{\parskip}{6pt plus 2pt minus 1pt}}
}{% if KOMA class
  \KOMAoptions{parskip=half}}
\makeatother
\usepackage{xcolor}
\makeatletter
\ifx\paragraph\undefined\else
  \let\oldparagraph\paragraph
  \renewcommand{\paragraph}{
    \@ifstar
      \xxxParagraphStar
      \xxxParagraphNoStar
  }
  \newcommand{\xxxParagraphStar}[1]{\oldparagraph*{#1}\mbox{}}
  \newcommand{\xxxParagraphNoStar}[1]{\oldparagraph{#1}\mbox{}}
\fi
\ifx\subparagraph\undefined\else
  \let\oldsubparagraph\subparagraph
  \renewcommand{\subparagraph}{
    \@ifstar
      \xxxSubParagraphStar
      \xxxSubParagraphNoStar
  }
  \newcommand{\xxxSubParagraphStar}[1]{\oldsubparagraph*{#1}\mbox{}}
  \newcommand{\xxxSubParagraphNoStar}[1]{\oldsubparagraph{#1}\mbox{}}
\fi
\makeatother

\providecommand{\tightlist}{%
  \setlength{\itemsep}{0pt}\setlength{\parskip}{0pt}}\usepackage{longtable,booktabs,array}
\usepackage{calc} % for calculating minipage widths
\usepackage{etoolbox}
\makeatletter
\patchcmd\longtable{\par}{\if@noskipsec\mbox{}\fi\par}{}{}
\makeatother
\IfFileExists{footnotehyper.sty}{\usepackage{footnotehyper}}{\usepackage{footnote}}
\makesavenoteenv{longtable}
\usepackage{graphicx}
\makeatletter
\def\maxwidth{\ifdim\Gin@nat@width>\linewidth\linewidth\else\Gin@nat@width\fi}
\def\maxheight{\ifdim\Gin@nat@height>\textheight\textheight\else\Gin@nat@height\fi}
\makeatother
\setkeys{Gin}{width=\maxwidth,height=\maxheight,keepaspectratio}
\makeatletter
\def\fps@figure{htbp}
\makeatother

\makeatletter
\@ifpackageloaded{caption}{}{\usepackage{caption}}
\AtBeginDocument{%
\ifdefined\contentsname
  \renewcommand*\contentsname{Table of contents}
\else
  \newcommand\contentsname{Table of contents}
\fi
\ifdefined\listfigurename
  \renewcommand*\listfigurename{List of Figures}
\else
  \newcommand\listfigurename{List of Figures}
\fi
\ifdefined\listtablename
  \renewcommand*\listtablename{List of Tables}
\else
  \newcommand\listtablename{List of Tables}
\fi
\ifdefined\figurename
  \renewcommand*\figurename{Figure}
\else
  \newcommand\figurename{Figure}
\fi
\ifdefined\tablename
  \renewcommand*\tablename{Table}
\else
  \newcommand\tablename{Table}
\fi
}
\@ifpackageloaded{float}{}{\usepackage{float}}
\floatstyle{ruled}
\@ifundefined{c@chapter}{\newfloat{codelisting}{h}{lop}}{\newfloat{codelisting}{h}{lop}[chapter]}
\floatname{codelisting}{Listing}

\makeatother
\makeatletter
\@ifpackageloaded{caption}{}{\usepackage{caption}}
\@ifpackageloaded{subcaption}{}{\usepackage{subcaption}}
\makeatother

\ifLuaTeX
  \usepackage{selnolig}  % disable illegal ligatures
\fi
\usepackage[authoryear]{natbib}
\usepackage{bookmark}

\IfFileExists{xurl.sty}{\usepackage{xurl}}{} % add URL line breaks if available
\hypersetup{
  pdftitle={Title},
  pdfauthor={Author 1; Author 2},
  pdfkeywords={3 to 6 keywords, that do not appear in the title},
  colorlinks=true,
  linkcolor={blue},
  filecolor={Maroon},
  citecolor={Blue},
  urlcolor={Blue},
  pdfcreator={LaTeX via pandoc}}

\newcommand{\anon}{1}

\begin{document}

\def\spacingset#1{\renewcommand{\baselinestretch}%
{#1}\small\normalsize} \spacingset{1}

%%%%%%%%%%%%%%%%%%%%%%%%%%%%%%%%%%%%%%%%%%%%%%%%%%%%%%%%%%%%%%%%%%%%%%%%%%%%%%

\if1\anon
{
  \title{\textbf{Walkinghood-Entropy}}
  \author{Andrew Elliott\thanks{All authors contributed equally to this work. Corresponding authors: \texttt{andrew.elliott@glasgow.ac.uk}, \texttt{stephen.law@cuhk.edu.hk}, \texttt{luis.ospina-forero@manchester.ac.uk}.}\\
    Department of Statistics, University of Glasgow\\
    Stephen Law\footnotemark[1]\\
    Department of Geography and Resource Management,\\
    Chinese University of Hong Kong,\\
    and\\
    Luis Ospina-Forero\footnotemark[1]\thanks{The three authors gratefully acknowledge both the Alan Turing Institute as well as the authors' current University affiliations.}\hspace{.2cm}\\
    Alliance Manchester Business School, University of Manchester}
  \maketitle
} \fi

\if0\anon
{
  \bigskip
  \bigskip
  \bigskip
  \begin{center}
    {\LARGE\bfseries Walkinghood-Entropy}
  \end{center}
  \medskip
} \fi

\if0\anon
{
  \bigskip
  \bigskip
  \bigskip
  \begin{center}
    {\LARGE\bfseries Walkinghood-Entropy}
  \end{center}
  \medskip
} \fi

\bigskip
\begin{abstract}
Cities evolve over long periods of time, and can be formed from top-down planning or organic bottom-up growth. %organically from the bottom-up. 
With the increasing availability of mapping technologies, there is growing interest in addressing quantitatively the characterisation of urban street-networks, particularly the extent to which a city is highly planned or less. %self-organised.
This work explores to what extent cities can be differentiated with varying degrees of regularity (as a proxy for plannedness) by leveraging work from urban planning (walking catchments), network science (graphlet counts) and information theory (entropy). To this end, the work proposes a street-network statistic called `Walkinghood-entropy', which captures the regularity of street-networks via the frequency of small road-layout configurations at the scale of walkable catchments or {\it walkinghoods}.
The ability of \we to capture street-network regularity is illustrated via two novel synthetic benchmark models 
and a novel manually curated dataset of UK and French cities. Furthermore, a comparative analysis against existing metrics is provided. %contrasting the performance of the \we statistics with alternative metrics in the characterisation of street-networks, this work also provides a comparative analysis of the differences and compatibilities of some of alternative metrics. 
Results show that Walking\-hood-En\-tro\-py provides a distinct signal to alternative statistics, offering a stronger and complementary characterisation of structural regularity in urban environments. %Furthermore we find that `\we' remains as an informative feature even while controlling for various urban indicators. 
% Please include a maximum of seven keywords
\end{abstract}

\noindent%
{\it Keywords:} street-network, regularity, plannedness, walkinghood, graphlets
%Walkhood-e, entropy, subgraphs 3 to 6 keywords, that do not appear in the title
\vfill

\newpage
\spacingset{1.8} % DON'T change the spacing!

\section{Introduction}\label{sec-intro}

Cities are artefacts of numerous interventions accumulated over long periods of time that bring people, ideas and culture together~\citep{glaeser2012triumph,florida2003cities}. They are shaped by top-down planning where the placement of every road, junction and park are positioned according to a pre-existing plan or design; or through organic bottom-up growth with changes to streets, parks, commercial and housing estates that evolves over time. Or some combination of these two approaches. Over the past century, the advent of motorised transport coupled with the influence of modernist planning have led to the rise of car-dependent urban form and suburban sprawl~\citep{jane1961death,duany2000suburban}. In recent decades, as exemplified by movements such as New Urbanism~\citep{calthorpe1993next} and 15-mins cities~\citep{logan2022x}, urban planning/design have shifted towards more compact, mixed-use, and thus more walkable and healthier urban environments~\citep{ewing2010travel,frank2005linking,frank2006many}. 
Within this context and coupled with the increasing availability of geographic data sources such as OpenStreetMap~\citep[e.g.][]{OpenStreetMap}, there is deepening interests in applying accessibility~\citep{hansen1959accessibility,geurs2004accessibility}, mobility~\citep{jarv2018dynamic}, and urban network analysis~\citep{Hillier1984,sevtsuk2012urban} to describe and characterise cities for planning purposes. This work focuses on the latter. Drawing from graph theory, urban network analysis examines the spatial configuration of street-networks, a class of planar-like networks with the aim of improving our understanding of, and informing, urban development~\citep{Haggett1969,Hillier1984,boeing2021off,boeing2021street}. For example, street-network centrality measures correlate with pedestrian movement~\citep{hillier2005network, penn1998configurational} and economic activity in cities~\citep{chiaradia2012compositional} thereby connecting spatial configuration and function (land use)~\citep{hillier1996cities}. This link motivates the use of spatial network methods in the urban planning process~\citep{karimi2012configurational}.

%A key limitation of current network-based measures is their tendency to emphasize either local measures, such as degree centrality (connectivity), or global ones, such as closeness centrality (integration), while overlooking the intermediate sub-structural configurations that lie in between the two scales. Although, some studies examine the intermediate-scale but only for specific types like cul-de-sac or three-way junctions, rather than comprehensively. As a result, our understanding of how urban street networks shape the characterisation of cities remains incomplete.

\subsection{Measuring the regularity and plannedness of cities}
\begin{figure}[htb]
\centering
    \includegraphics[width=0.28\linewidth]{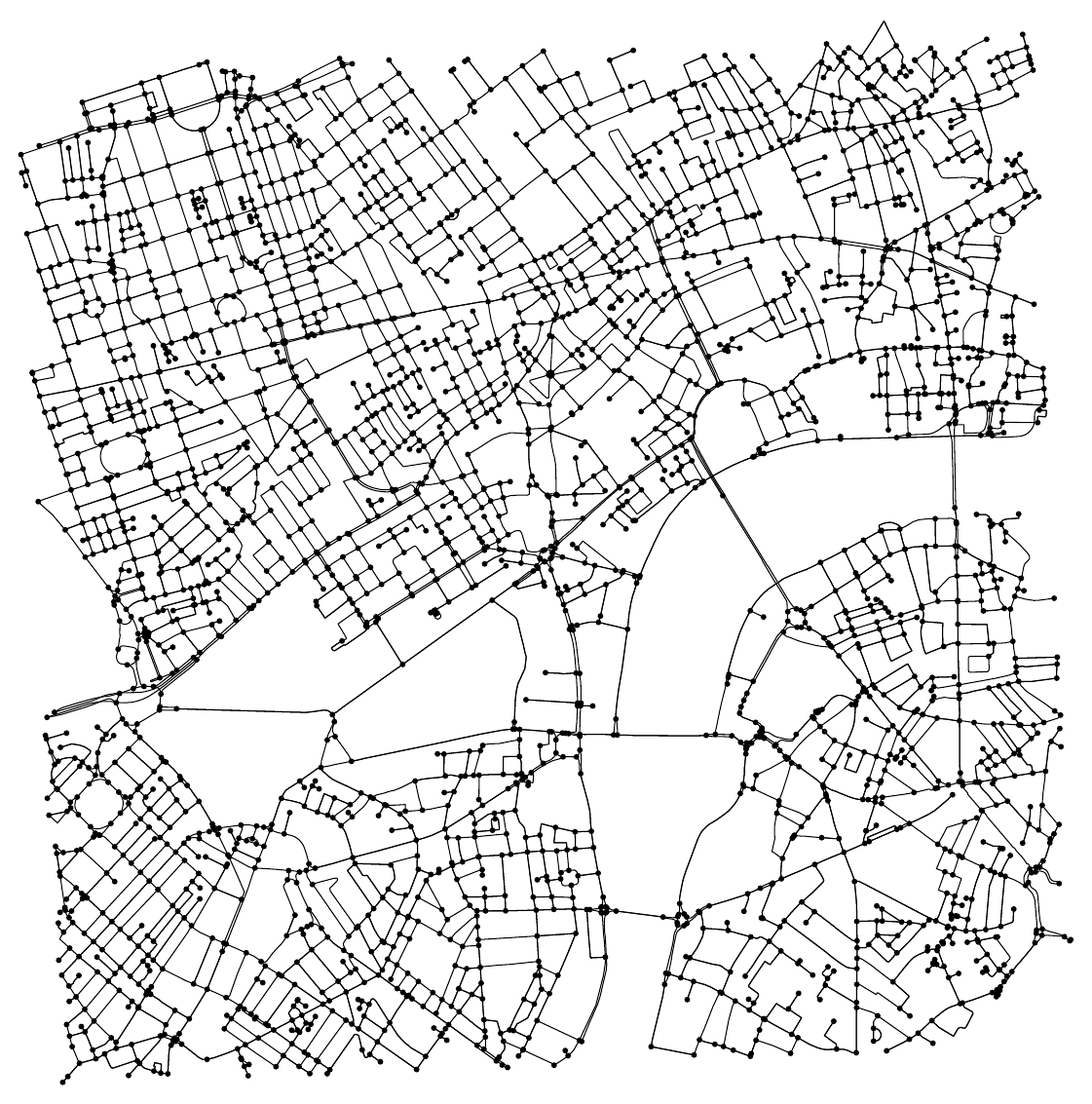}
    \includegraphics[width=0.28\linewidth]{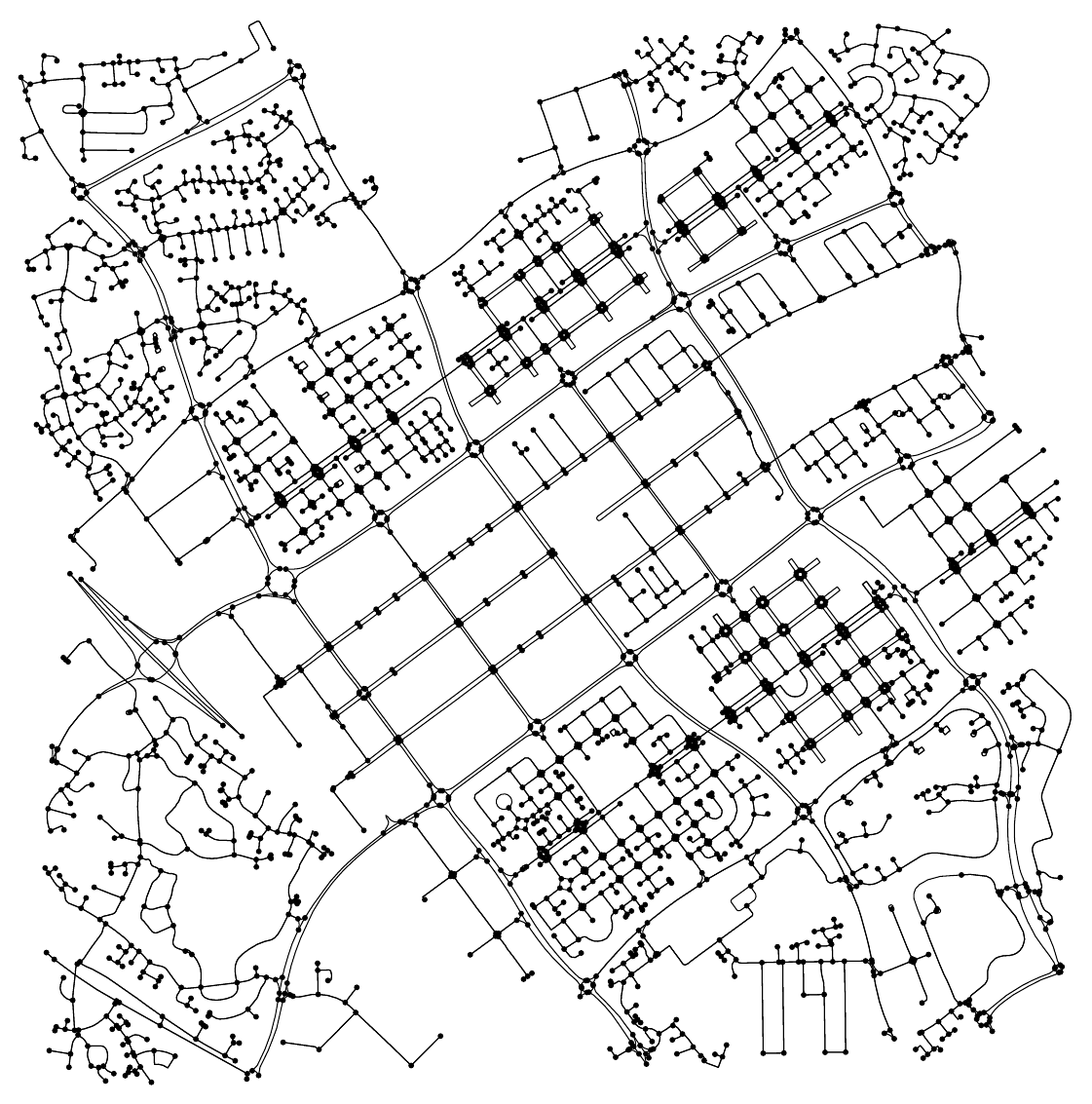}
    \includegraphics[width=0.28\linewidth]{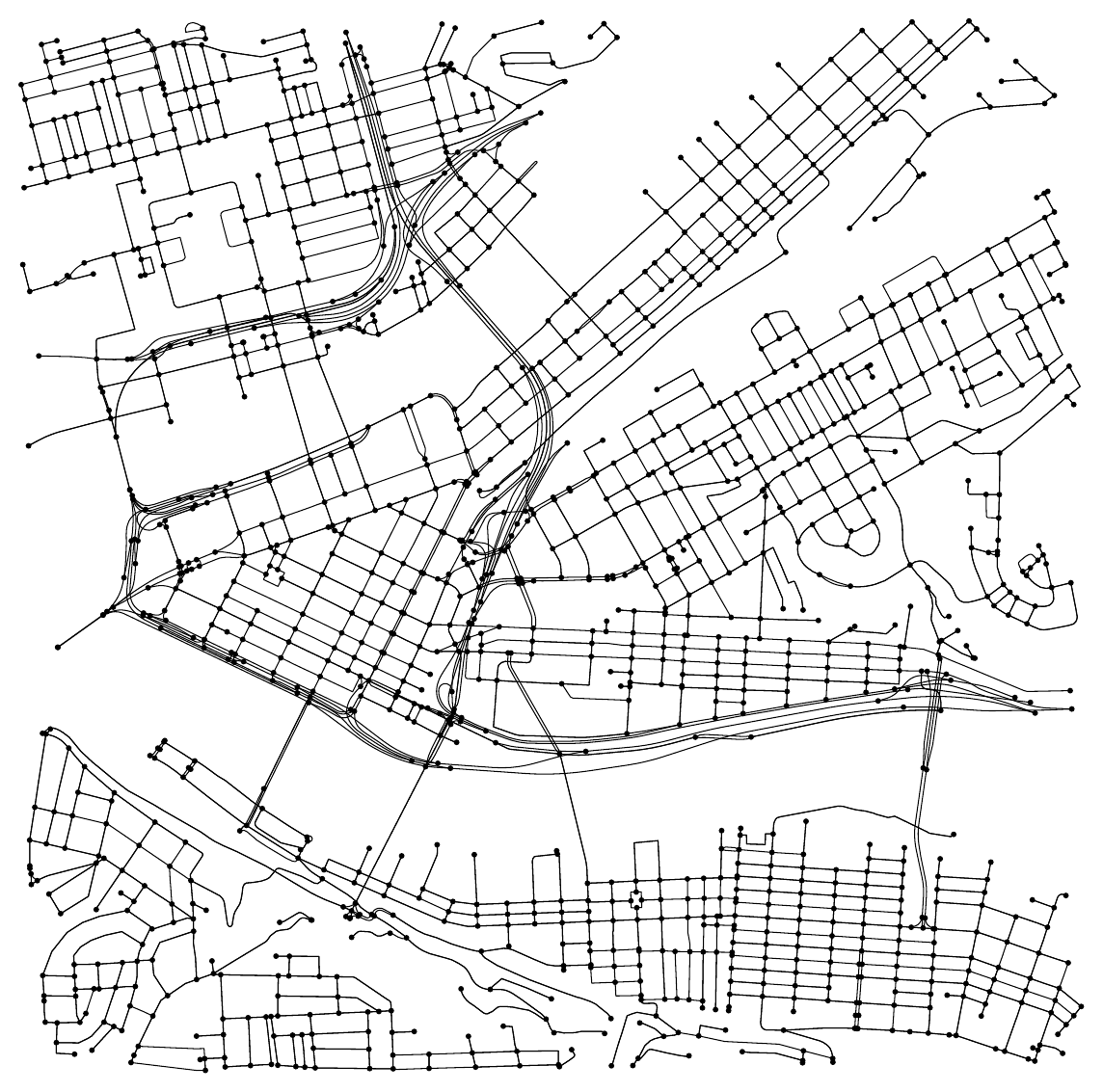}
    \caption{London (left), Milton Keynes (centre) and Pittsburgh (right).
    }
    \label{fig:comparison}
\end{figure}

A recurring question is how cities evolve and urbanise overtime~\citep{strano2012elementary} and specifically the extent to which a city is highly planned or self-organised~\citep{Cardillo2006, wang2015resilience}. Seminal work of~\citet{alexander1965city} entitled, ``A City is not a Tree'', argues that natural grown cities are seen to be more ``semi-lattice-like'' whereas more modernly planned cities are seemingly more ``tree-like''~\citep{huang2022city}.  
This was furthered by \cite{marshall2004streets}, who classified street networks into grid, tree, and radial-like or by \cite{southworth2013streets} into gridiron, fragmented, warped, loops and lollipops. Much of these early works characterise street network types according to their geometric attributes often visually, leaving a gap for more nuanced characterizations. 
In relation to these early works, \cite{xie2007measuring} proposed quantitative measures such as treeness and circuitness in describing the branching and circuitry nature of road networks. Recent studies have tried to characterise a cities' griddedness in accordance to its street-network edge-level properties. For example, \citet{Courtat2011} proposed a local organic ratio using the number of dead-ends and unfinished crossings as a descriptive measure for less planned cities. Building on \cite{buhl2004efficiency}, \citet{Cardillo2006} applied the local meshedness coefficient, which measures the ratio of the number of urban blocks (faces) to its maximal number in a planar graph, and found that it can descriptively distinguish between tree-like (0.1), grid-like (0.3) and organic-like (1.0) cities. In another approach, \citet{gudmundsson2013entropy,Boeing2018} characterised cities by proposing a street angle entropy measure, capturing the regularity of orientation. More recently, \cite{boeing2021off} extended this research by developing a composite griddedness index that includes the straightness of street and the number of intersections for characterising U.S. cities. 
This work argues that these previous street-network measures do not fully capture the configuration patterns of a street-network. For example, simple measures such as intersection/node density are not able to capture how the street-network is configured while more complex measures such as organic ratio would only consider the regularity of dead-ends but not all possible configurations. An example of the former is that when comparing the neighbourhoods within an 800m radius from their respective city centre, new towns such as Milton Keynes, as shown in Fig. \ref{fig:comparison} (centre), have surprisingly similar nodes/edges density to old cities like London despite the visual differences in their configurations and structures (Fig. \ref{fig:comparison}, left). On the other hand, measures such as orientation entropy have difficulty capturing higher order structures as a grid-like city whose grid-structure changes orientation. A relevant example of this difficulty is Pittsburgh in the US as shown in Fig. \ref{fig:comparison} (right) which has a regular grid system but whose orientation is shaped by the river. Thus, despite Pittsburgh's regular grid, the changing orientation clashes with the ideal condition of orientation entropy which assumes a constant angular orientation. 

\vspace{-0.8cm}
\subsection{Towards a street-network configuration measure of regularity}
This work address the gaps of the current methods used to track changes in the regularity or plannedness of cities by considering two previously uncombined elements in the characterisation of a city. First, drawing from urban planning literature~\citep{UTF1999},  focusing on a neighbourhood level scale to reflect the spacial unit at which humans engage with a city— e.g. via walking in pedestrian-oriented cities 
%(i.e., a walking-hood)
or via driving in car-centric cities. %(i.e., a driving-hood). 
Second, inspired by network science, a meso-scale extraction of more intricate and nuanced sub-structural patterns of cities through small road-layout configurations (street-network graphlets), and which sit between local features (e.g. degree centrality) and global features (e.g. closeness centrality). These two elements are combined via the information inspired entropy theory into a new method for characterising street structural regularity pattern at the neighbourhood scale termed '\we' or \wes for short. 

Overall, this work makes four key contributions: (1) a first reasonably sized and manually curated dataset of labelled planned-and-less-planned street-networks with 58 UK and 71 French urban areas ; (2) \we, a method designed to capture richer street-network patterns at the neighbourhood scale; (3) to our knowledge, the first systematic empirical study comparing multiple street network characterization statistics for assessing regularity as a proxy of plannedness% for a collection of cities
; and (4) construction of two novel synthetic street network benchmarks to characterise the performance of street network measures, alongside a comparative evaluation of such measures. %(including \we). 
The rest of the document is organised as follows: Sec.~\ref{sec.methods} first describes the manually curated dataset and discusses what is considered as a planned and less-planned city; then describes previous methods for the characterisation of street-networks; the proposed method \we; two synthetic street-network generative models, and the setup of a real-world classification experiment. Sec.~\ref{sec.results}, the synthetic models and manually curated dataset are used to assess the performance of the proposed method and of previous methods. Lastly, Sec.~\ref{sec.conc} provides conclusions and future directions.
\vspace{-0.5cm}

\section{Materials and methods}\label{sec.methods}

Most cities are neither entirely self-organised or top-down planned but is rather a collage of neighbourhoods sitting on the plannedness spectrum and are constantly evolving. Here plannedness is encapsulated by the following two elements: i. less planned cities -the urban area is ``grown by a largely self-organised historical process with limited central agency'' and ii. more planned cities –the urban area is ``grown from a largely single plan''~\citep{Cardillo2006}. 
%Given this notion of plannedness, a self-organised process would lead to (less planned) cities showing greater diversity in their configuration while the top-down process would lead to (more planned) cities that exhibit greater regularity or homogeneity in their structure~\citep{wang2015resilience, Cardillo2006}. 
Importantly, we are not implying all planned city have a recursive configuration but rather cities, due to their centrally-planned processes, are more likely to exhibit recursive characteristics than less planned ones, which have evolved over time.
%Building on these descriptions, this research proposes a new metric for characterising the regularity of street-network patterns, which can serve as a proxy to the plannedness of cities. Thus, this section starts by defining street-networks, the newly curated dataset of labelled cities, the alternative metrics proposed for the characterisation of street-networks, the new proposed \we statistic, and finally the novel benchmarks used in this paper.

\vspace{-0.5cm}
\subsection{Street-Networks and planar graphs}\label{sec:streetnets}
A well-established approach in urban science is to model the physical layout or the morphology of cities as street networks~\citep[][]{Newman_2018_book_aa, Barthelemy2018}. Here, a network or graph $G=(V,E)$ is formed by a set $V$ of nodes representing the intersection/junctions between streets (or a dead-end), and a set of edges $E \subset V\times V$ representing streets between pairs of intersections/dead-ends. %(and/or between and intersection and a dead-end). %In urban planning literature, this is otherwise known as the primal approach~\citep{porta2006network}.
$G$ is said to be a directed graph if the tuple $(a,b)\in E, a,b\in V, a\neq b$, is ordered, allowing the inclusion of one-way streets 
direction
if desired.
%is easily encoded in a directed graph. 
Additional 
%road 
information can be encoded by matrices of node ($L_{n\times  k}$) and edge attributes ($W_{n\times n}$), with $n=|V|$ and $k$ the number of node attributes. For example, $L$ could provide latitude and longitude of each node/intersection, and entry $w_{i,j}$ of $W$, %$i,j,\in \{1,2,\dots,n\}$ 
could provide the length of the street that goes from intersection $i$ to intersection $j$. The methodology presented in this work, considers undirected graphs but with street length information and junction (node) co-ordinates.
In general, street-networks could be considered as planar networks, i.e. a network that can be embedded (or ``drawn'') in a two dimensional Euclidean plane such that no edge ``crosses'' or intersects any other edge in the graph except at a node at which they are both incident~\citep{Nishizeki_1988_Planar-graphs_wh}. However, this work will not consider street-networks as planar due to cities being embedded in a 3-dimensional space where structures such as overpasses/bridges over roads can lead to non-planarity. 

\vspace{-0.5cm}
\subsection{A new plannedness street-network dataset}\label{sec:dataset}
Previous literature describes historic cities, which evolved over longer periods, as more organic, less regular (recursive), and therefore ``{\it less planned}''~\citep{karimi1997spatial} and post-war  new towns as more deliberately and rapidly ``{\it planned}'', and often more regular (recursive)~\citep{karimi2017evidence}. Nonetheless, it should not be assumed that all historic cities are less planned such as Beijing in China or Kyoto in Japan~\citep{wang2015resilience}. Similarly, it should not be assumed that all new towns are more regular, as many recent new towns, such as Poundbury in the UK, which tries to replicate the organic urban morphology of historic places. Thus, the relationship between regularity and plannedness is unlikely to be perfect. However, it can be argued that the street-networks of historic towns, such as those in the UK, have evolved more organically over time in contrast to the new towns that were centrally planned and rapidly constructed following the war. Additionally, contemporary urban developments may also exhibit less regularity due to a diminished demand for large-scale projects, coupled with a growing preference for more organically structured, walkable grids reminiscent of historical urban layouts~\citep{calthorpe1993next,duany2000suburban}.

\begin{figure}%\begin figure is to make it float.
\begin{minipage}[b]{0.34\textwidth}
\centering
%\footnotesize
%\begin{tabular}{|c|c|c|c|}
%\hline
%Country & Planned & Less Plnd & Total\\
%\hline
%UK     & 30 & 28 & 58 \\
%France & 32 & 39 & 71 \\
%Total  & 62 & 67 & 129 \\
%\hline
%\end{tabular}
\begin{tabular}{|c|c|c|}
\hline
Country & UK & France \\
\hline
Planned      & 30  & 32 \\ 
Less Planned & 28  & 39 \\  \hline
Total        & 58  & 71  \\
\hline
\end{tabular}
\captionof{table}{Curated data.}
\label{tab:num_cities}
\end{minipage}
\begin{minipage}[b]{0.64\textwidth}
\centering
\includegraphics[height=4.5cm]{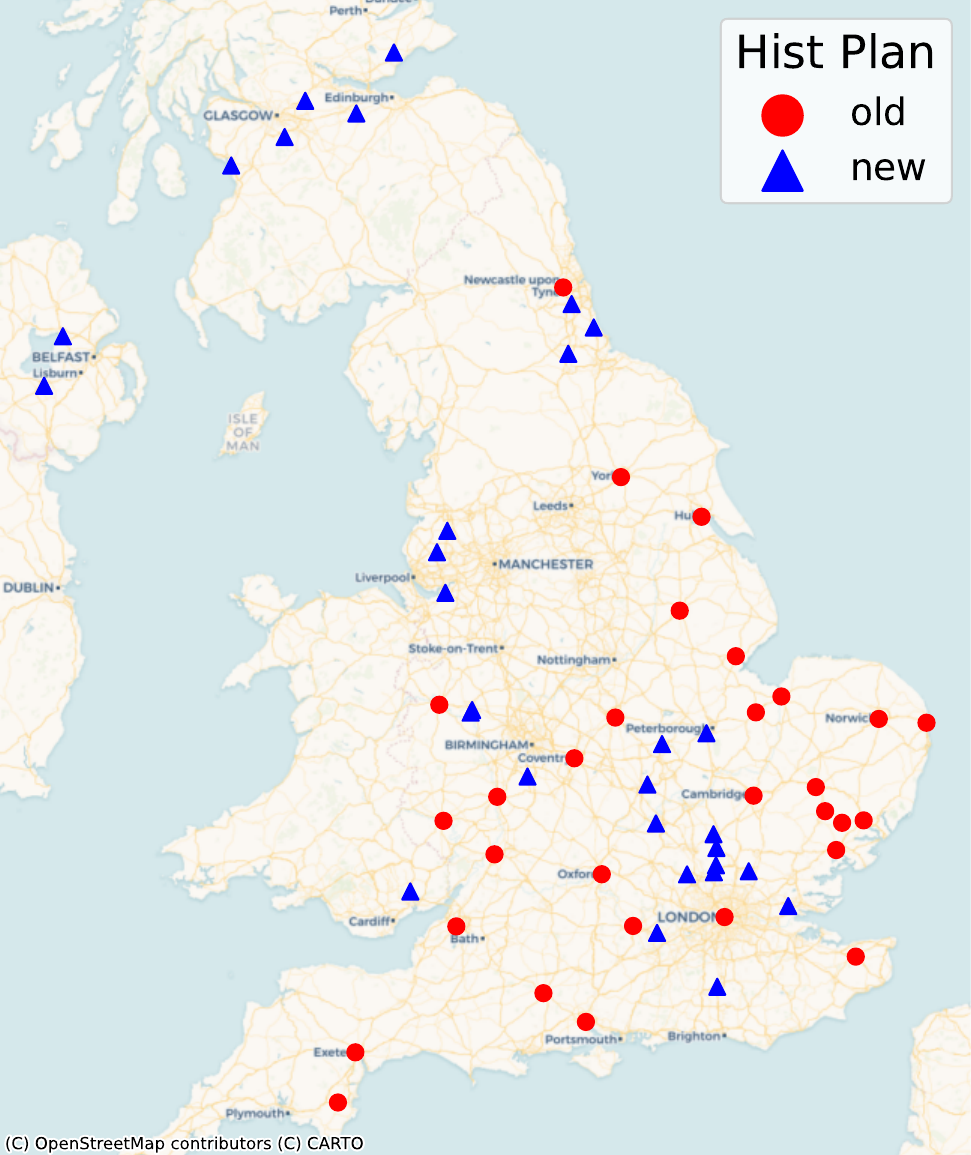}
\includegraphics[height=4.5cm]{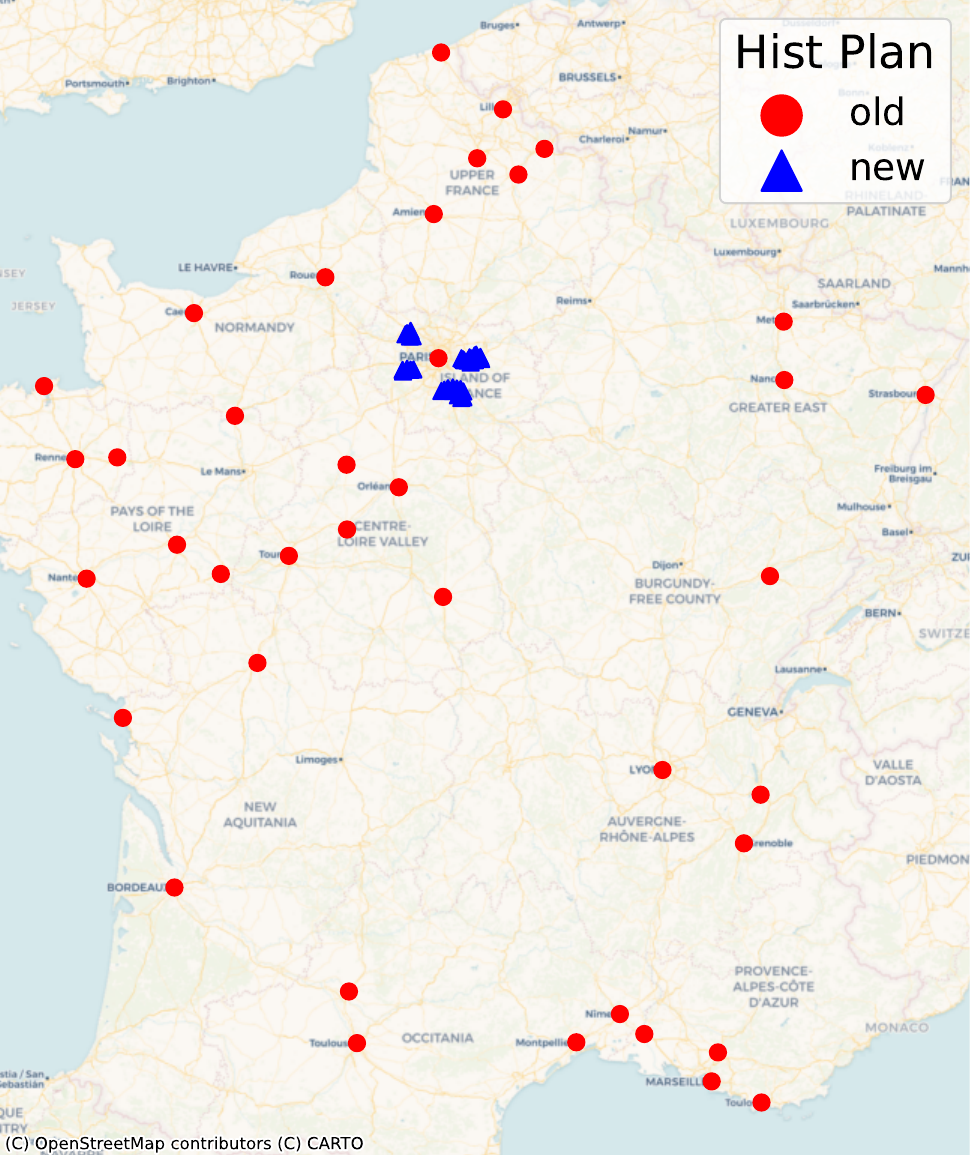}
\captionof{figure}{New and historic towns, UK (left), France (right).}
\label{fig:newtownsLocation}
\end{minipage}
\end{figure}

Given the severe lack of openly available street-network data with "plannedness" labels,  this works develop a curated dataset from OpenStreetMap~\citep{OpenStreetMap} using the OSMnx Python library~\citep{boeing2017osmnx} and which initially collected 65 cities from the UK and 95 from France. % with corresponding labels of planned and less-planned.
The collection and curation procedure is as follows: the first list of cities is created by codifying the 30 most populated cities in the UK in 1523~\citep{Hoskins2014-yd} and the 39 most populated cities in France in 1600 as less regular/planned. This work assumes that the most populated cities built in Europe between 1500-1600 have evolved organically over longer periods and are thus less planned. Selection over earlier periods was not done because some of the most populated regions before 1500-1600 did not develop into large cities.  Next, a second list of cities is added by codifying 34 urban areas in the UK and 56 urban areas in France from their respective New Town Policies, as more planned. In the UK, `New Towns' refers to towns built from 1946 to the late 1970s under the New Town Act of 1946-1970~\citep{aldridge2017british} (\url{https://www.legislation.gov.uk/ukpga/1946/68/contents/enacted}). Similarly in France, `Ville Nouvelles' refers to new towns built from 1970 to 1990. Specifically, this work selects those built under the 1965 Schéma directeur d’aménagement et d’urbanisme de la région parisienne (Development and Town Planning Master Plan for the Paris Region) (\url{https://fr.wikipedia.org/wiki/Politique_des_villes_nouvelles_françaises} - Named neighbourhoods of new towns only in the Ille de France region have been included). These urban areas were assumed to be more top-down and centrally planned and thus possibly express greater regularity.
To encode the road layout to a graph, the road centre line % network 
is retrieved from OpenStreetMap via OSMnx and Nominatim geocodes (\url{ https://github.com/osm-search/Nominatim}) for each city within a $D \times D$ bounding box, centred on the geocoded address, with $D$ set at 4km. The data obtained were plotted using street length information, as well as the latitude and longitude information %(retrieved along with the street-network from OpenStreetMap) 
and cross-checked with Google Maps to ensure accurate geocoding. After extracting the street-network, a filtering procedure followed: First, newly extracted new towns were cross-checked with historical map of areas in both the UK and France to ensure the extracted street-network did not include large areas of historic cities and thus avoid confusion in the labelling of new towns/more planned or historic/less planned. Additionally,  only cities with more than 500 nodes are retained to exclude towns that are too small. The filtering process resulted in the final selection of 58 cities in the UK and 71 cities in France. Table~\ref{tab:num_cities} provides a summary. %of the number of planned and less planned cities in the created dataset. 
Fig. \ref{fig:newtownsLocation} shows the location of new and old towns for the UK context (left) and for the French context (right). The full list of the cities and additional formatting and curation details can be found in the appendix.

\vspace{-0.5cm}
\subsection{Previous methods on street-network characterisation}\label{sec:prevMeasures}

Despite the advent of open street-network online mappings there has been limited research that tries to characterise a city or district ``regularity'' or ``plannedness'' by its street-network attributes~\citep[e.g.][]{Cardillo2006,Courtat2011,Boeing2018,liu2025urban}. This can partially be attributed to both fuzziness of the definition and difficulty on collecting ground truth data in characterising cities, however, a few measures have been proposed:

\textbf{Meshedness coefficient:} \citet{Cardillo2006} characterised urban street patterns locally via the meshedness coefficient $M$, which takes the ratio between the number of street blocks of a planar graph $|E|-|V|+1$, (number regions of the plane enclosed by edges, i.e.  bounded faces), relative to its maximal number in a planar graph $2|V|-5$. Formally:
\begin{equation}
    M=\frac{|E|-|V|+1}{2|V|-5}, \label{meshedness}
\end{equation}
\noindent
where $|E|$ are the number of edges and $|V|$ are the number of nodes.\\
\textbf{Organic ratio:} \citet{Courtat2011} characterised street-networks through a first-order local organic ratio $O$: %using the degree distribution of the graph:
\begin{equation}
    O=\frac{n_1+n_3}{|V| - n_2}, \label{organic}
\end{equation}
\noindent
where $n_1$ is the number of dead-ends (nodes with only 1 edge), 
$n_2$ the number of junctions with only 2 options e.g. a corner, and  
$n_3$ the number of unfinished crossings/T junctions.\\
\textbf{Orientation entropy:} \citet{Boeing2018} proposed dividing the bearings of each road/edge into 36 equal spaced bins of the [-5,355] degree range, and calculating entropy over the frequency of binned orientations observed over the whole network. Thus, given the vector of the number of occurrences of edge bearings in each of the 36 bins $C=[m_1,m_2,\dots, m_{36}]$, orientation entropy is defined as:
\begin{equation}
H^{(o)} = - \sum_{m \in C} \frac{m}{|E|} \log_a \frac{m}{|E|},
\end{equation}
where $a$ is the base of the logarithm. The author also proposed a min-max normalisation. This work uses the orientation entropy measure as implemented in \emph{osmnx} (details at \url{https://github.com/gboeing/osmnx/blob/main/osmnx/bearing.py}).

\vspace{-0.5cm}
\subsection{\we}\label{sec.wkh}
Several limitations still remain among the approaches previously mentioned. Orientation entropy assumes regular or planned grid patterns exhibit minimal angular variance, while organic ratio assumes planned cities have less proportions of cul-de-sacs and tree-like features. While existing measures acknowledge various spatial scales, they have yet to comprehensively incorporate the meso-level structures that define the scaled environments in which humans interact and mobilise in a city. Thus, this work proposes a method that captures the regularity of complex patterns more typically found in post-war planned cities at a scale which better aligns with how humans experience the city~\citep{UTF1999}. 

\begin{figure}[hbt]
\centering
\includegraphics[width=0.27\textwidth]{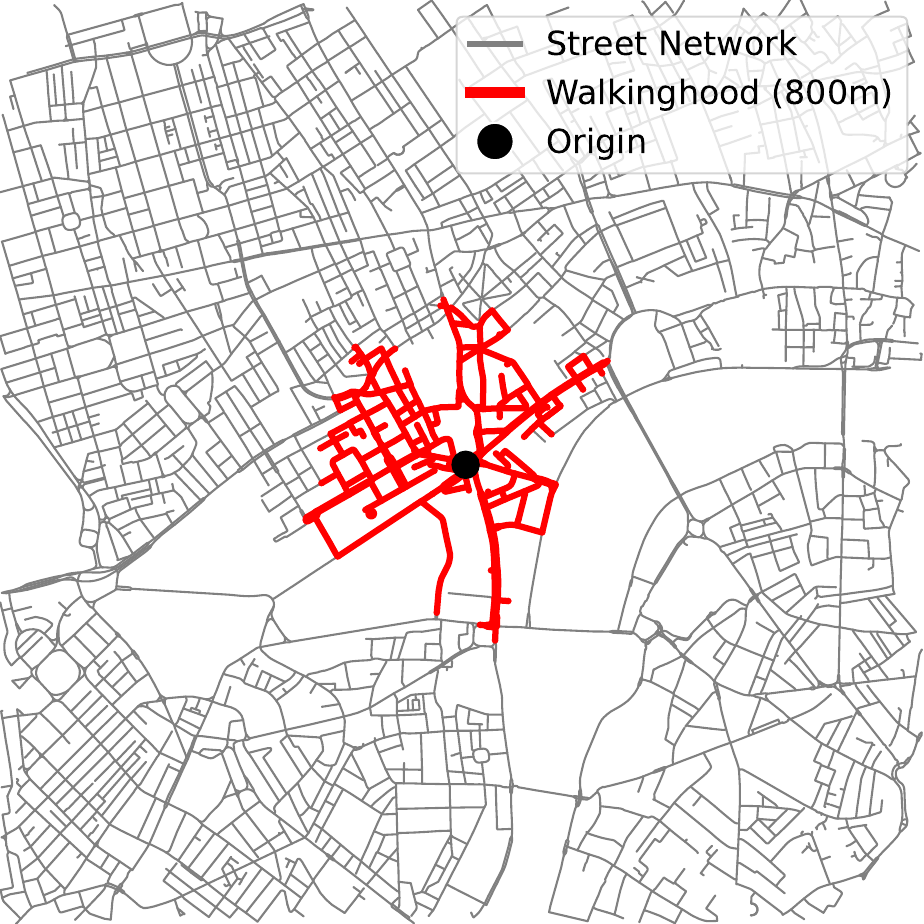}
\includegraphics[width=0.27\textwidth]{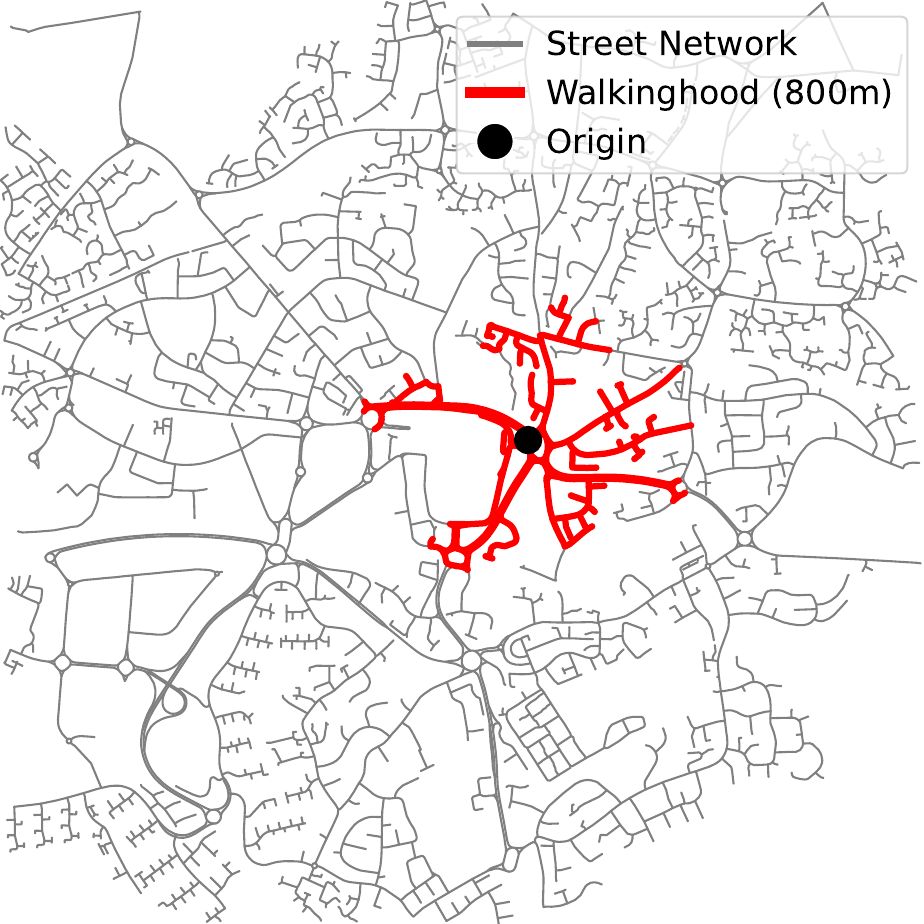}
\includegraphics[width=0.27\textwidth]{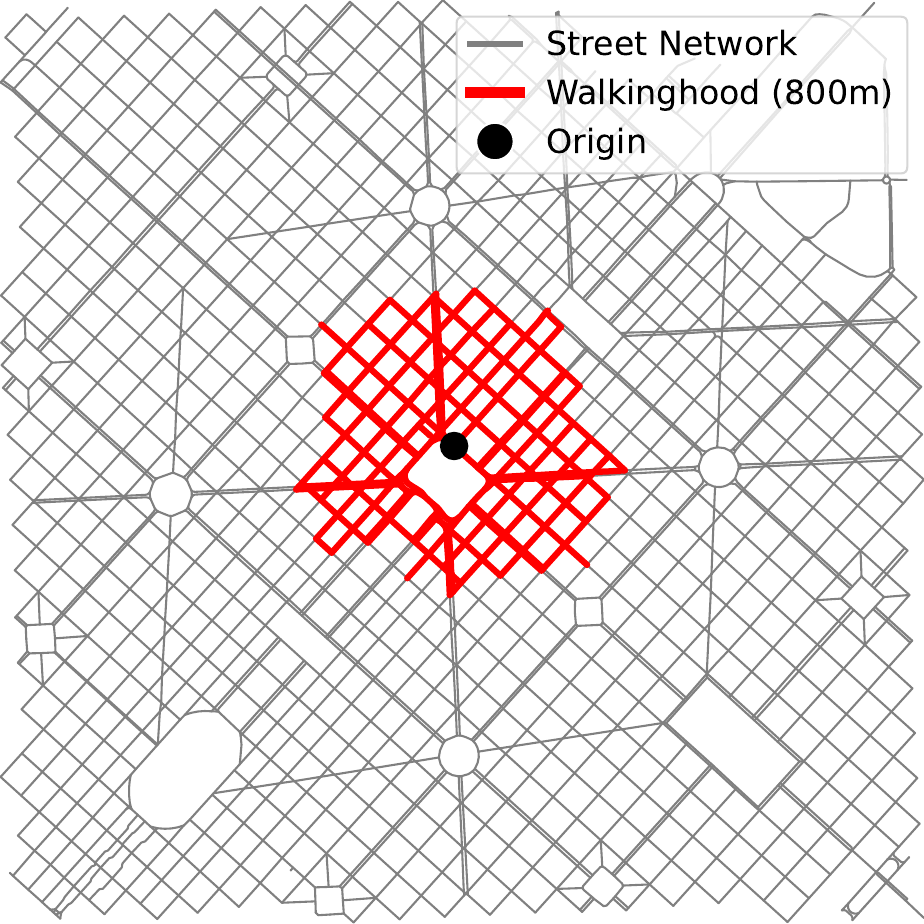}
\caption{A walkable catchment of 800 meters (10 mins walking distance), in London (left), Bracknell (centre) and La Plata (right).}
\label{fig_walkinghood} 
\end{figure}

\textbf{Walkinghoods:} Inspired by planning literature~\citep{EwingCervero2010}, this work 
considers
%captures 
the 
%spatial 
scale at which people typically interact with their urban environment - defined by a 
%5- or 10-
5/10
minute walk (400m/800m respectively) - which we term a {\it Walkinghood}.  
These cut-off catchment limits are commonly used in urban planning policy and research to assess accessibility, as they correspond with typical walking trips~\citep{manaugh2011validating} and aligns with the 
%popular 
urban planning goal of creating sustainable 5, 10, 15 or x-minutes cities~\citep{logan2022x}.
Formally, let $V=\{x_1,x_2,...,x_n\}$ be the set of nodes/points in space representing the junctions or dead-ends in a street-network $G=(V,E)$. A walkinghood can be constructed from any point $c$ along a road in a city which can take any location along an edge. The walkinghood subgraph at point $c$ and fixed catchment radius $r$, noted as $\wkh^r_c = (V^r_c,E^r_c)$ and defined by the node set $V^r_c \subset V$ and edge set, $E^r_c \subset E$, with $V^r_c = \{x \in V : \ d(x,c) \leq r\}$, where $d(a,c)$ is the weighted (e.g. street length) minimum network distance~\citep{Newman_2018_book_aa} between points $a$ and $c$. If $a$ and $c$ correspond to nodes, classic weighted network distance is used, if $c$ is part away along a street, the distance along said street is added in the calculation of the network distances between $a$ and the respective closest intersection of the street where $c$ lays. $E^r_c$ is composed of all edges which are possible to be ``walked'' completely within the given distance catchment radius $r$, i.e. $E^r_c =  \left\{ (a,b) \in E:   \text{min}(d(c,a),d(c,b)) + d(a,b) \leq r  \right\}$. %, where $d$ is the weighted network distance function  and $r$ is the distance (or time) catchment radius constraint. 
Fig. \ref{fig_walkinghood} provides an illustrative example of the junctions and roads that are part of a Walkinghood with radius $r=800$ meters for London, Bracknell and La Plata. 

\begin{figure*}[htb]
\centering
\includegraphics[width=0.9\textwidth]{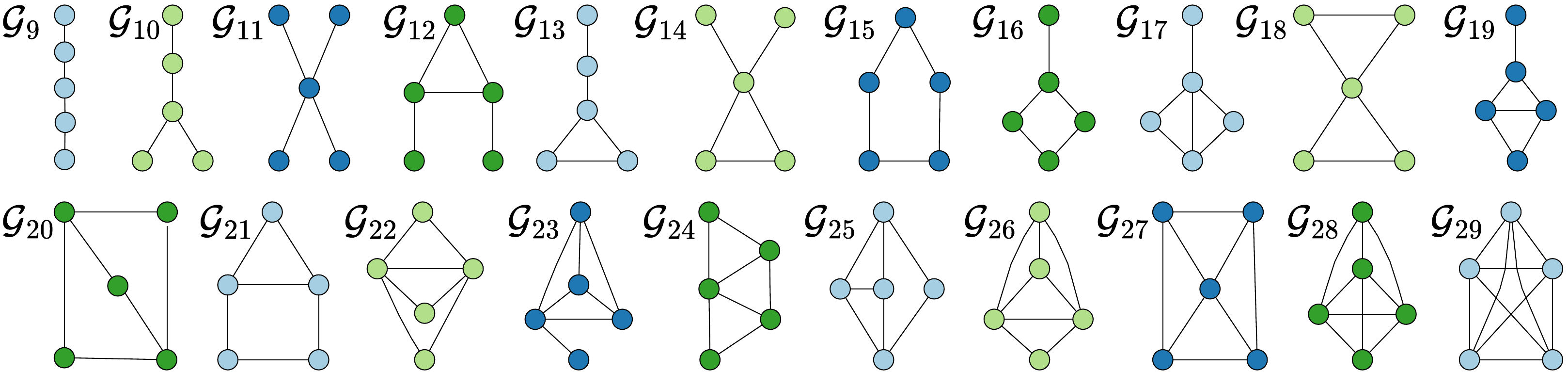}
\caption{Illustration of each of the Graphlet on 5 nodes/junctions.}
\label{fig:graphlet} 
\end{figure*}

\vspace{-0.5cm}
\textbf{Graphlet Characterisation:} In contrast to alternative metrics for street-network characterization (Sec.~\ref{sec:prevMeasures}) where focus is on global statistics or the lack of consideration of higher order graph structure, \we considers a two stage characterization. A first stage is given by the creation of the multiple walkinghoods throughout the street-network, and then as a second stage, each individual walkinghood is characterised. 
One popular method for characterising networks is via so called Graphlets - unique configurations of small groups of nodes which in case of street networks correspond to junction layouts. Counting the frequency of the occurrence of these graphlets has been often used as a good way to characterise and understand the structure of networks. For example, Graphlets have been used to characterise relevant structures in biological networks~\citep{Milo_2002_network_aa,Ali_2014_netdis_aa}, or assess changes trough time in the structure of financial networks~\citep{Ospina-Forero_2023_OWN_aa}, or in aiding modelling selection for random graphs, or for simple direct network comparison between two distinct networks~\citep{Ali_2014_netdis_aa,Wegner_2017_netemd_aa,Przulj_2007_network_aa,Ospina-Forero_2018_OWN_aa}.
Fig.~\ref{fig:graphlet} provides an illustration of the different graphlets that appear on 5 nodes. 
\vspace{-0.5cm}

Graphlet measures often consider the occurrence of graphlets on 3, 4 and 5 nodes, however in this work only graphlets on $5$ nodes will be used. A single size is selected so that there are no co-occurrent counts of smaller graphlets that could be included within the larger graphlets, and  a size of $5$ is selected over $3$ and $4$ to allow a more nuanced view of larger structural elements. For example, a 4-way junction with no streets connecting the peripheral junctions/dead-ends with themselves could be represented by graphlet $\mathcal{G}_{11}$.

\subsubsection{Walkhood-Entropy as a measurement of regularity}\label{sec.wkhe}
For a given street-network $G$ with a geographical embedded bounding box of area $D \times D$, (e.g.~$D$=4km, see Sec.~\ref{sec:dataset}), \we ($\wesEq$) assess the regularity of the street-network structure by capturing the diversity of a selected group of small road layout configurations (graphlets), across most walkinghoods in $G$ with catchment radius $r$ 
%present within $G$ 
as:
\begin{equation}
\wesEq_r
=
\sum_{j \in \mathcal{T}}
H_2( [ K_j( \wkh^r_{c_{ab}} ) :  (a,b) \in E^* ] )
,
\label{eq:finalWalkinghoodEntropy}
\end{equation}
where $\mathcal{T}$ is the set of values indexing the group of graphlets of interest (in this work $\mathcal{T}=\{10,11,12,...,29\}$ - see Fig.~\ref{fig:graphlet}), $\wkh^r_{c_{ab}}$ is the walkinghood of radius $r$ with starting point given by the mid-point $c$ of edge $(a,b)$; 
where $K_j(.)$ is a function that provides the total number of occurrences of a graphlet $\mathcal{G}_j,$ within the respective walkinghood; and where $H_2$ is a function that computes the entropy of a set of values $\{z_1,z_2,...,z_m\},\, m \in \mathbb{Z}$, by the entropy function $-\sum_x p(x) \log_2 p(x)$. Finally, $E^*$ is the set of edges that would be included in the original street-network $G$ if only a bounding box, with the same centre, but of sides $(D-2r) \times (D-2r)$ where used to extract the street-network $G$ instead of the original $D \times D$ box.
This restriction is used to avoid boundary effects~\citep{gil2017street} when creating walkinghoods close to the limits of the street-network. 
It should be noted that \wes is bounded by zero to the left while unbounded to right due to the total number of occurrences of individual graphlets not being bounded (depend on the network size). 
Additionally graphlets $9$ (street chain) are initially excluded from $\mathcal{T}$ (although can be optionally included back in) as this is the most ubiquitous configurations in real-world street-networks and therefore rather than complementing the signal of other graphlets, they may instead mask to the joint signal of other configurations whose appearance is much more reduced.

In this work we suggest walkinghoods of radius $r=800$m corresponding to the idea of a 10 minute walk from planning literature~\citep{EwingCervero2010}. %Thus, 
Unless otherwise stated, this work will only use walkinghoods 
%based in 
of 
$800$m in 
%the computation 
%of 
the proposed \we statistics, and 
thus, 
%this is why 
we simplify the notation 
%in the rest of the document 
from $\wesEq_{800}$ to \wes. Python, R, and the ORCA library are used to compute \wes and obtain the graphlet counts~\citep{Hocevar_2014_count_aa,Rcran,Hocevar_2016_orca_aa}.

\vspace{-0.5cm}
\subsubsection{A bounded alternative for Walkinghood-Entropy}

$\wesEq_r$ is bounded by zero to left and is unbounded to the right. Not being fully bounded can be inconvenient when comparing street networks of significant different sizes, particularly as larger cities have a greater chance than smaller cities to add diversity in their configuration. Therefore, a fully bounded zero-one version of the proposed $\wesEq_r$ via a binning strategy of the graphlet counts on the walkinghoods referred to as \web, ($\wesbEq_r$), is provided:
\begin{equation}
\wesbEq_r
=
\sum_{j \in |\mathcal{T}| }
\frac{1}{|\mathcal{T}| \times log_2(\# NNBins_j)}
H_2(\text{ChebyBin}(
%\mathcal{G}
 [ K_j( \wkh^r_{c_{ab}} ) :  (a,b) \in E^* ]
))
,
  \label{eq:finalWalkinghoodEntropyBin}
\end{equation}
where $c_{ab}$, $E^*$, $\wkh^r_{c_{ab}}$, $K_j(.)$ and $\mathcal{T}$ are still defined as in Equation \ref{eq:finalWalkinghoodEntropy}. The function $\text{ChebyBin(.)}$ performs a binning strategy by transforming the count values $K_j(.) \in \mathbb{N}$ to the bin they are assigned using
the following distribution agnostic binning based on the Chebyshev's inequality~\citep{Hogg_2005_book_aa}:
\[
 \left\{-\infty, \, \bar{X} - u S, \, \bar{X} - u S + \frac{1\times2u S}{\#\text{Bins}-2},\, \hdots \, , \bar{X} - u S + \frac{i \times 2u S}{\#\text{Bins}-2}, \, \hdots \,  ,\bar{X} + u S, \, \infty \right\} \, 
,
\]
with i=1,...,\#\text{Bins}-2, $\bar{X}$ and $S$ the mean and standard deviation of the sample of values of $ [ K_j( \wkh^r_{c_{ab}} ) :  (a,b) \in E^* ]$. $\#\text{Bins}$ is a user provided number of bins. $\#\text{NNBins$_j$}$ is the resulting number of non-negative bins for the respective graphlet, i.e. bins whose upper bin break is greater or equal to zero. Thus, the denominator $|\mathcal{T}|  log_2(\#NNBins_j)$ normalises the statistic $\wesbEq_r$ with respect to the number of different graphlets and the number of possible non-negative bins. This leads to a value between $0$ and $1$. 

For non-constant count distributions of graphlets, applying this binning with $u=\sqrt{\frac{1}{0.05}} \approx 4.5$ as used in this work, implies that the probability of values falling outside of the range $\bar{X} - u S$ , $\bar{X} + u S$ is less or equal to 0.05 as per Chebyshev's inequality. Graphlet count distributions that are constant (e.g. all values being zero), Chebyshev's inequality cannot be applied (division by zero), however as constant count corresponds to distributions with $0$ entropy this case can be dealt tribally by taking $H_2$ equal to zero.

It is noted that this binning strategy is used as, in general, the distribution of each of the graphlet counts could have unusual behaviours such as multimodality or long heavy right-hand tails. This work uses 102 as the number of bins to use in subsequent sections, i.e. 100 bins between the Chebyshev's range $\bar{X} -u S$ to $\bar{X} + u S$ plus the two additional bins to capture values falling to the left and right of this range. Finally, another minor variant to normalize \we was partly considered by adjusting for local density, thus replacing the entropy in E.q.~\ref{eq:finalWalkinghoodEntropy} with conditional entropy. See App. for full details and  performance.

\vspace{-0.5cm}
\subsection{Synthetic models of planned street-networks}
To illustrate the behaviour of \wes over a wider spectrum of street-network configurations, two synthetic street-network models are considered to simulate different forms of regularity. %in cities.

\vspace{-0.5cm}
\subsubsection{Grid model}\label{sec.gridmode}

The first synthetic model, (grid model) , is an idealised case of street-network regularity, a perfect grid, that allows for an intuitive comparison of the proposed \we and alternative measures to assess regularity. This model, while not the most realistic, gives a clear benchmark to measure the performance of each planned/regularity measure. %in a very controlled environment where the dynamic between `noise' and regularity are easily controlled.
The grid model starts from a perfectly planned gridded city (e.g. a square lattice graph), the regular gridded structure is then deformed by introducing dead end streets/closed alleyways within the bounds of the original grid. Unless otherwise noted, 80 metres is used as the standard edge/street length as an approximation of the median length of streets in Western Europe of 78 metres as per \citet{boeing2021street}. The alleyway length is set as 32m to be 40\% of the edge length to maintain the disconnected alley structure.  This degree of deformation is controlled via a single parameter $p$. In detail:

\begin{enumerate}
\tightlist
  \item Construct an undirected square grid of $l \times l$, $l \in \mathbb{N}$ ,  points/nodes and constant edge length 
  $80$ metres 
  running north to south and west to east. 
    \item Given a fixed probability $p \in [0,1]$, for each original edge running from east to west: 
%    in the original graph: 
    \begin{enumerate}
\tightlist
        \item 
          If not on the northern limit of the grid, add an alley from the centre of the edge to the north of length 32 metres with probability $p$.
        \item 
        If not on the southern edge of the grid
        add an alley from the centre of the edge to the south of length  32 metres with probability $p$ 
    \end{enumerate}
    \item For each edge running from north to south in the original graph: 
    \begin{enumerate}
\tightlist
        \item 
        If not on the western edge of the grid
        add an alley from the centre of the edge to the west of length  32 metres with probability $p$ 
        \item 
        If not on the eastern edge of the grid
        add an alley from the centre of the edge to the east of length 32 metres with probability $p$ 
    \end{enumerate}
\end{enumerate}

\begin{figure}[t]
\includegraphics[width=\linewidth]{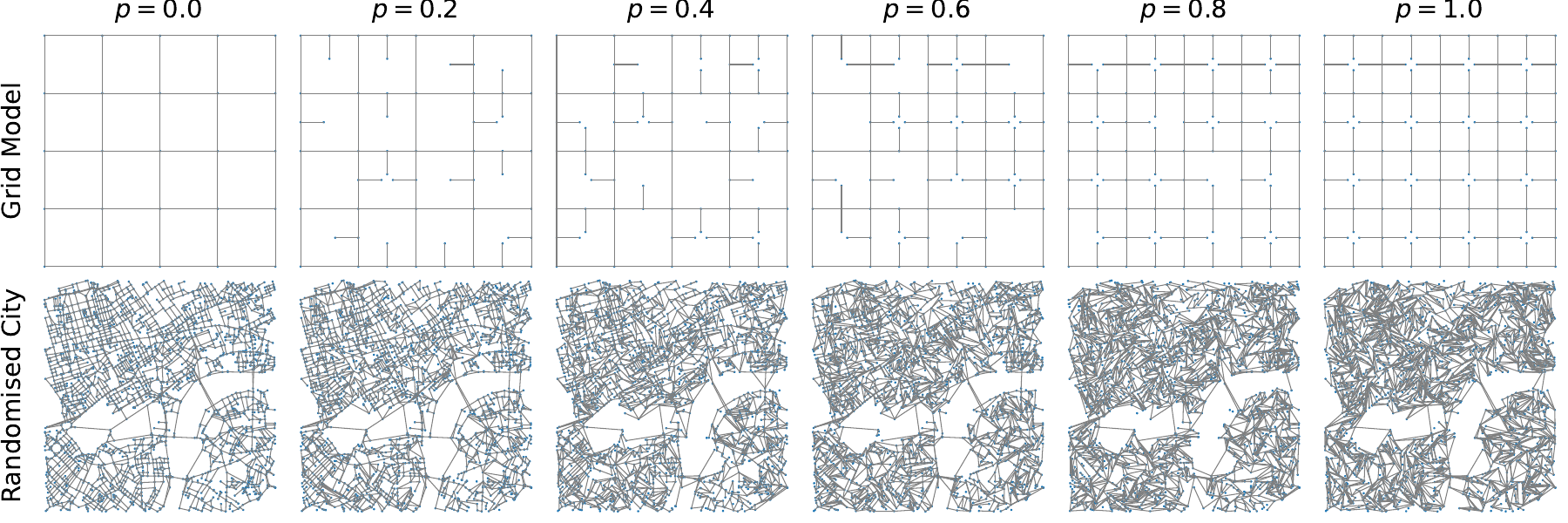}
\caption{ Grid model and  randomised city model (London) for different values of $p$.}% $l=5$ meters.}
\label{fig:gridcityModel}
\end{figure}

Fig.~\ref{fig:gridcityModel} illustrates how this 
%synthetic 
model oscillates between two uniform configurations. %(apart from the graph boundaries). 
For $p=0$, a perfect grid is maintained, and for $p=1$ each edge of the original graph has a new junction placed in the middle of the edge, from which two additional straight edges of length 32 meters appear. In edges at the boundary of the original graph, or at the limits of the starting grid, only one edge is created. 

%\begin{figure}[htb]
%\begin{minipage}[b]{0.56\textwidth}
%\centering
%    \includegraphics[trim={2.9cm 0 2.9cm 0},clip,width=0.12\paperwidth]{figs/gridExamples/0.pdf}
%    \includegraphics[trim={2.9cm 0 2.9cm 0},clip,width=0.12\paperwidth]{figs/gridExamples/0_5.pdf}
%    \includegraphics[trim={2.9cm 0 2.9cm 0},clip,width=0.12\paperwidth]{figs/gridExamples/1_0.pdf}
%\captionof{figure}{Illustration of grid based city model}% $l=5$ meters.}
%\label{fig:gridModel}
%\end{minipage}
%\begin{minipage}[b]{0.43\textwidth}
%\centering
%\includegraphics[width=0.17\paperwidth]{figs/0_0.pdf}
%\includegraphics[width=0.17\paperwidth]{figs/0_5.pdf}
%\captionof{figure}{Illustration of randomised city network model for London.}
%\label{fig_cityrand}
%\end{minipage}
%\end{figure}

\vspace{-0.5cm}
\subsubsection{Randomised City Network Model}\label{sec.randomseed}

The previous grid model is not able to mimic many of the structural characteristics seen in real cities as the complex rules and processes which underpin the development %of a more planned or less planned city 
are highly challenging to codify.
In this approach the implicit structure of real cities is exploited instead to provide an initial realistic structure. This new synthetic network model transitions between the given real world street-network, to a randomised but somewhat realistic version of said city.
To maintain a level of realism of the randomised networks 4 constraints are enforced. First, the number of edges and node locations (junctions) is fixed in order to maintain the overall graph density and junction layout. Second, street-networks although embedded in 3D space are still close to planarity, thus in this model edge re-wiring is restricted to be planar. Third, roads between junctions in real cities tend not to be that long unlike on a highway, thus any edges added have a restricted length. Finally, local road density is maintained in order %for the randomised/deformed city 
to have the same approximate number of roads in each area. 

Formally, the generation approach is 
as follows
%given 
%by the following steps 
for a given probability of edge deformation $p\in [0,1]$ and a given seed street-network with node location and street length information:

\begin{enumerate}
\tightlist
\item Remove each edge of length $\le$400m in the seed network with probability $p$. % 
\item Replace each removed edge with an edge between a randomly selected pair of nodes:
\begin{itemize}
\tightlist
\item which do not already have an edge between them (or is not a self loop).
\item whose distance (computed using haversine) to each other is less than 400m.
\item Are both less than 400m metres from the centre of the respective removed edge (computed as the average longitude and latitude of it's nodes) with distance computed via haversine. 
\item Maintain planarity if a new edge is placed between them.
\end{itemize}
\end{enumerate}
\noindent
%Due to the nature of this generation namely the complex conditions that are used to maintain some level of realism and the resampling required to maintain it, 
This work uses an optimised routine of this generation (see App. %\ref{sec:algoSyntheticBenchmark}
for details). Fig. \ref{fig:gridcityModel} illustrates the randomised city network model using the street-network of London, and the randomised/deformed London seed network with $p=0.5$. While the overall shape of the city has been maintained, the structure of the road network is strongly randomised containing little of the inherent structure 
in the original city graph at $p=0$.

%\begin{figure}[t]%[htb!]
%\centering
%\begin{tabular}{ccc}
%$p=0$ & $p=0.7$ \\
%\includegraphics[width=6.2cm]{figs/0_0.pdf}
%&
%\includegraphics[width=6.2cm]{figs/0_7.pdf}\\
%&
%\end{tabular}
%\caption{ (Left) The London street-network (equal to a randomised city network model using $p=0$). (Right) outcome of the randomised city network model using London as seed and edge deformation probability $p=0.7$.}
%\label{fig_cityrand} 
%\end{figure}

\vspace{-0.5cm}
\subsection{Plan vs Less-Planned Empirical Classification Analysis}\label{sec.classification_exp_design}

In addition to the performance evaluation on the two synthetic street-network models, a third experiment focused on results from the best subset variable selection procedure based on the Akaike Information Criterium (AIC) of the logistic regression model classifying a given set of Cities into ``less planned'' ($Y=0$) and ``{planned}'' ($Y=1$) in order to obtain more detailed information of the performance and synergies %and 
%complementarities 
between the 
different variables %and plannedness statistics 
is considered. Thus, for any given variable subset size $k$, this experiment reports the set of $k$ variables with lowest corresponding model AIC among all logistic regression models with exactly $k$ variables.
In addition to \we, Meshedness, Organic ratio, Orientation entropy, two control variables are also introduced: {\it log(\#Nodes)}, for the effect of graph size/number of nodes; and ({\it Wkh-800-Avg Nodes}), a walkinghood size control variable specific to the proposed \we statistics, which computes the average number of nodes within 800m walkinghoods in a street-network.

%In order to obtain more detailed information of the synergies and complementarities between the different variables and plannedness statistics considered, the results from the best subset variable selection procedure based on the AIC of the logistic regression model classifying the given set of Cities labels into ``less planned'' ($Y=0$) and ``{planned}'' ($Y=1$) is used. For any given variable subset size $k$, $k \in \{1,2,...,p\}$, this experiment reports the set of $k$ variables with lowest corresponding model AIC among all logistic regression models with exactly $k$ variables.

%It should be noted that in this work the UK and France cities datasets are not used jointly or simultaneously,  as the UK cities dataset was used in the development of the \we statistics, i.e. \wes, \wesb.  The French cities are used instead as an independent dataset in which the performance of the final proposed \we statistics can independently be assessed.

\vspace{-0.5cm}
\section{Results}\label{sec.results}

The \we statistics are evaluated in three stages. First, Sec.~\ref{sec.wkhd_rad_scale_orbits}, employs the grid model to illustrate how the \we statistics mimic the expected behaviour of the changes in the regularity of street-networks. Second in Sec.~\ref{sec:results_comparison}, the two synthetic models are employed to compare and highlight the behaviour of alternative statistics. Lastly, the third stage shows a real-world application in a binary classification task with the newly collated dataset of UK and French street-networks in Sec.~\ref{sec.results.logistic}. 

\vspace{-0.5cm}
\subsection{Behaviour of \we in the Grid Model}
\label{sec.wkhd_rad_scale_orbits}

\begin{figure}[htb] %[htb!]
\includegraphics[width=\textwidth]{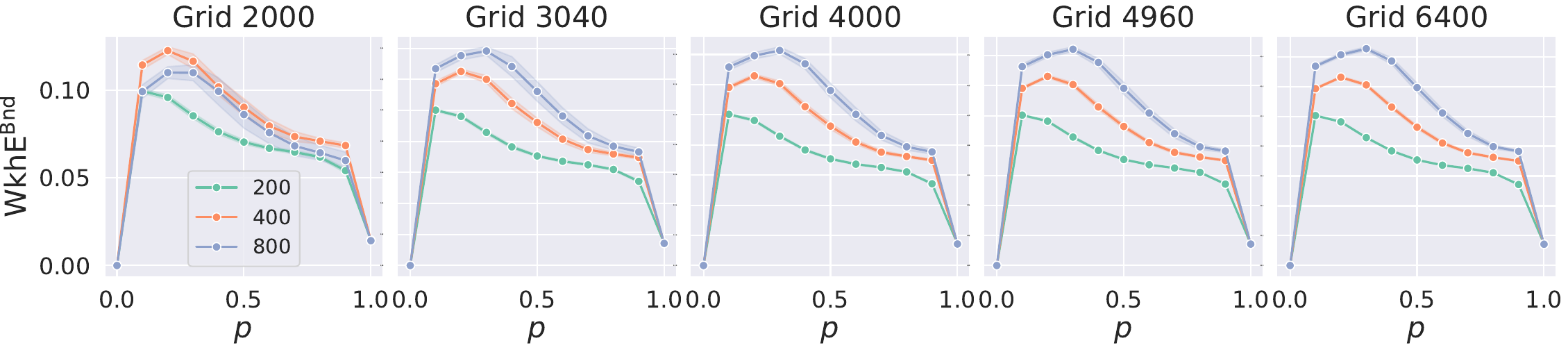}
% this is the version from october 26
\caption{ Mean \wesb over 100 replicates of the synthetic grid model varying the probability of adding alleyways $p$, and walkinghoods radius, and grid size. Shaded areas represent one standard deviation. Similar results are observed for \wes (see App.).}
\label{fig.wke_radius_grid}
\end{figure}

\we defines walkinghoods of 800m radius as they relate to the urban planning idea of 10-minutes or more broadly x-minutes cities,  where individuals can reach most of their daily products and services within a x-minutes walking catchment~\citep{logan2022x}. However, as cities do not grow at the same rate and may not consider walking as the only mode of local transport or interaction, the idea of walkinghoods (at 800m radius) may not be the most appropriate for all cases. In the US, for example, cities tend to be oriented towards people using vehicles. Thus, in such cases a different radius should be considered to better capture the overall regularity of the street-networks by means of an equivalent catchment area to walkinghoods, e.g. ``\textit{drivinghoods}''. Therefore, to provide an initial idea of how changes in the radius may impact the overall behaviour of \we in cities of different sizes, albeit with the same overall structure,  this section shows the proposed statistics for radii of $200$m, $400$m and $800$m under the synthetic Grid street-network model (given in Sec.~\ref{sec.gridmode}) for varying street-network sizes. In this experiment, 100 synthetic grid networks are generated and evaluated via \wes and \wesb for each deformation parameter $p \in \{0,0.1,0.2,\hdots,1\}$, and for grid sizes of $2000\times 2000$ meters, $3040\times 3040$, $4000\times 4000$, $4960\times 4960$ and $6400\times 6400$ meters, (equivalent to grid sizes of $26 \times 26$, $39 \times 39$, $51 \times 51$, $63 \times 63$, $81 \times 81$ nodes and with a starting street length of 80 metres). Fig. \ref{fig.wke_radius_grid} shows these results.

\vspace{-0.5cm}

Four main outcomes can be seen from Fig. \ref{fig.wke_radius_grid} for \wesb (similar results were obtained for \wes). %, see App.). 
(1) The overall shape of the curves (inverted U), match the desired behaviour for the proposed \we statistics. Given that the network starts from a fully regular structure, the \we statistics start with values of zero and then increase as the alleyway addition probability $p$ starts to increase. Similarly, as the probability $p$ gets closer to 1 a new regular street-network structure starts to appear (see Fig. \ref{fig:gridcityModel}) thus implying that values of the \we statistics should again decrease. However, for values of $p$ in between the extremes (0<p<1) the regularity of the observed networks is broken thus leading to larger \we values and the observed and expected inverted U shape shown. It should be noted that the value at $p=0$ of the \we statistics is zero as the walkinghoods of each edge are identical. However, the value at $p=1$ is slightly larger than at $p=0$ as there will be slight differences in the resulting walkinghoods that stem from the presence of two different starting edge types, alleys on one hand, and edges that are connected to the original junctions on the other. (2) For any given radius, similar values of the average of the \wes/\wesb are obtained irrespective of the street-network size, apart from the combination of 800m radius in the grid length of 2000m. This similarity indicates the potential of the \we statistics to assess correctly a similar level of regularity for cities that have the same overall structure despite the street-networks being of considerably different sizes% (e.g. up to  4 times the area)
. (3) The fluctuation in values of the \we with a radius of $800$ in the smallest grid considered (2000m) are caused by using a radius that is too large in relation to the street-network length. On a grid length of 2000m, a radius of 800m leads to individual walkinghoods with diameters that are close to 80\% of the grid length. Therefore multiple walkinghoods will contain substantial overlap which in turn bias their similarity and thus lead to a reduction of the overall magnitude of any of the \we statistics. However, as shown in Fig. \ref{fig.wke_radius_grid} this issue does not occur for the larger grid lengths using any of the radii where most walkinghoods have little to no overlap. %Finally, (4), it is noted that although still affected, \wesb is less susceptible to this issue  (values of \wesb do not fall as much as \wes in the 2000 grid, the 800m).

%In the remaining of the document the of 800m is used unless otherwise stated.
\vspace{-0.5cm}
\subsection{Alternative approaches on synthetic benchmarks}\label{sec:results_comparison}
% Given the initial intuition provided about the impact in radius changes and street-network sizes, albeit on a single network model, 
The following sections provide additional detail and intuition on the behaviour of the \we statistics and how it compares to alternative statistics (Sec.~\ref{sec:prevMeasures}).

\vspace{-0.5cm}
\subsubsection{Grid Model}
\begin{figure}[htb]
\centering
\includegraphics[width=1\linewidth]{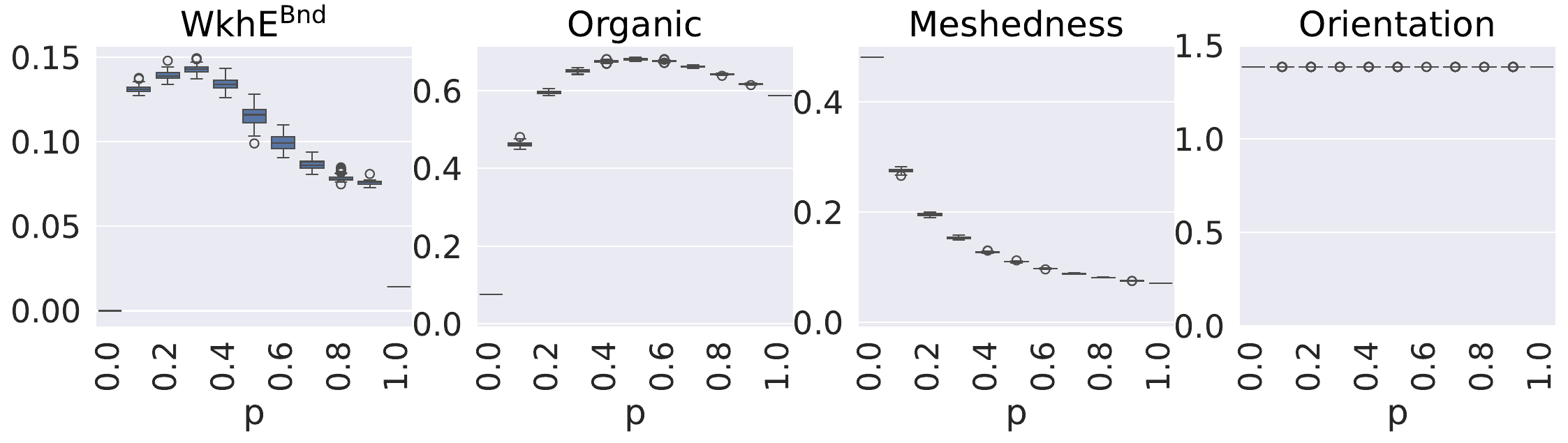} 
% october 26 version 
    \caption{Performance of \we and alternative statistics in the evaluation of plannedness of networks from the synthetic grid model. Grid length of $4000\times4000$ meters. 100 replicates are used for each $p$. Similar results are observed for \wes.}% (see App.).}
    \label{fig:competitorsGrid}%used in other parts now
\end{figure}

Starting with a regular grid street network spanning $4000\times4000$ at $p=0$, and then moving away from by the inclusion of more alleys as $p$ increases, Fig. \ref{fig:competitorsGrid} shows the ability to detect the changes in regularity of these street-networks by the \we statistics and alternative measures.

Fig.~\ref{fig:competitorsGrid} shows that \we statistics correctly identify the regularity of the grid networks when approaching $p=0$ and $p=1$ (as shown in the previous section). In contrast,  alternative metrics such as Meshedness coefficient and Orientation entropy, have some difficulty at differentiating the regular structure found at $p=1$ from less regular structures found at lower values of $p$. However, Organic ratio shows a behaviour closer to what is expected by continuously increasing as $p$ increases and then slowly decreasing values as $p$ start to increase towards $1$. This behaviour is not unsurprising, as the term $n_1+n_3$, which counts the number of T-junctions and alleys strongly aligns with this grid model. This is unlike \we which is more structure agnostic.
The Meshedness coefficient shows values decreasing monotonically as a function of $p$, and thus does not highlight the regularity present in this benchmark for large $p$. %However, this may not be as surprising as overall the Meshedness coefficient is seemingly more successful on differentiating a grid-like graph vs a tree(lollipop)-like graph rather than with a medieval(organic)-like graph\citep{Cardillo2006}. 
Lastly, orientation entropy seems to provide the worst performance within this experiment. The measure is essentially flat over the range of values of $p$ in this benchmark with relatively small ($\approx 10^{-5}$) amounts of variation over this range. As discussed in section~\ref{sec.methods}, orientation entropy computes entropy of the bearings or angles of roads and in this benchmark there are only 4 possible orientations ($\{0,90,180,270\}$). As north-south alleys are added at the same rate as east-west alleys, the probability of observing each of the orientations is approximately even, giving an orientation entropy of $ln(4)\approx 1.3863$ as seen in the plot. However, it should be noted that if alleys are added at a more diverse set of angles, more variation in orientation entropy would be observed, (while the change would not impact the other graph based measures).
%\textcolor{red}{
In conclusion for this section, \wes, \wesb, Meshedness coefficient and Organic ratio (to some extent) are the only measures able to capture the regularity of networks generated via this grid model.
%}
%However, as this model considers a very simplistic view from real street-networks, the following Section provides a comparison based on the street-networks of three cities: London (mix patterns), La Plata (complex gridiron-like) and Bracknell (tree-like).

\subsubsection{Randomised City Network Model}\label{sec.resuls.ramdomstreetnet}

\begin{figure}[!htb] %[htb!]
 \centering
\includegraphics{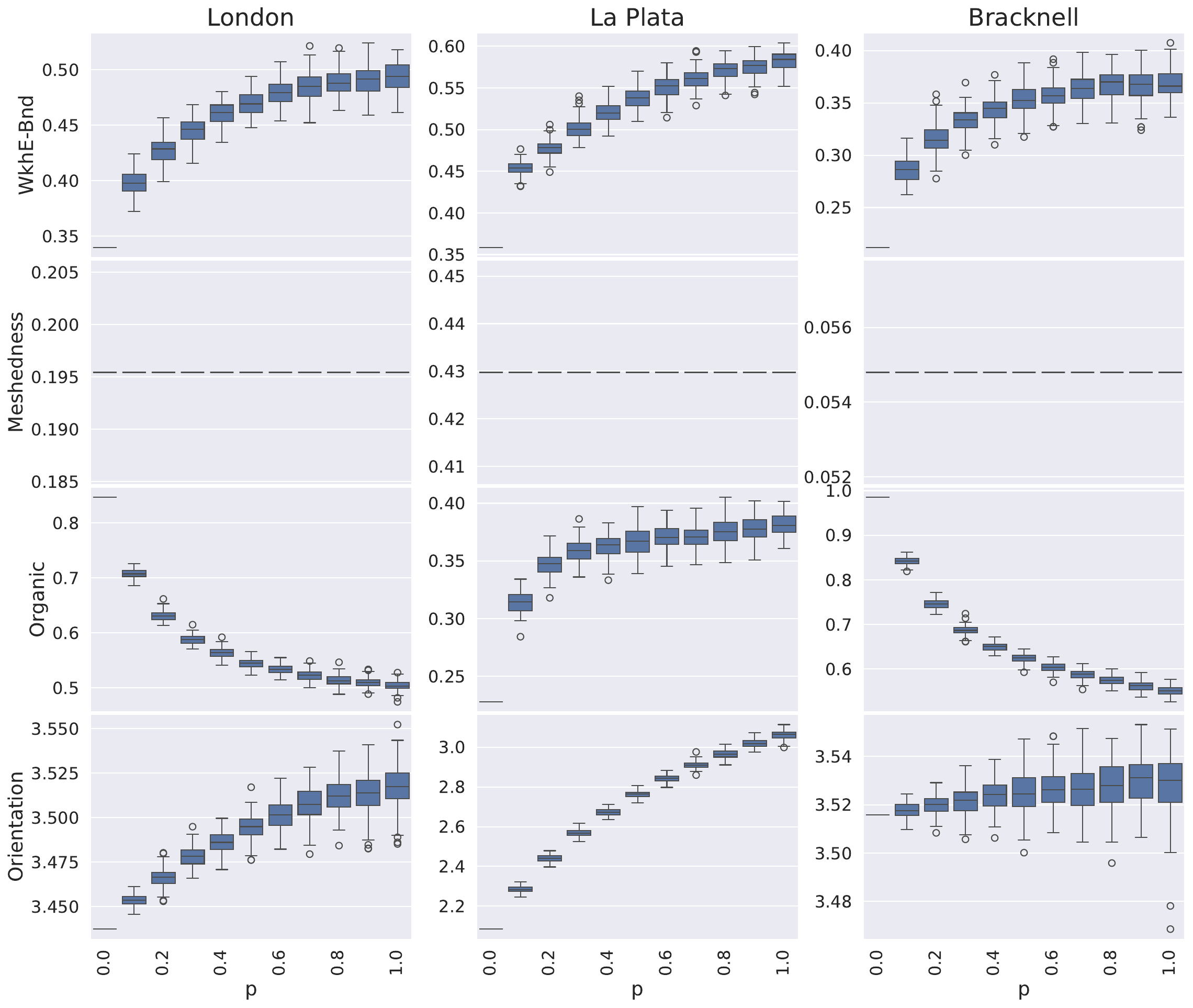} 
% version from october 26
\caption{\wesb and alternative statistics in the randomised city network models in London (organically grown), Bracknell (more planned tree-like city), and La Plata (griddeon-like with shortcuts) - see Fig.~\ref{fig_walkinghood}. Similar results are observed for \wes.% (see App.).
}
\label{fig:competitorsSeed}
\end{figure}

To provide more insight on the \we statistics and alternative statistics, the randomised city network model which better mimics many of the structural characteristics seen in real cities is used. Here the model starts the randomisation from three cities: London (mix patterns), La Plata (complex gridiron-like) and Bracknell (tree-like). % (see Fig. \ref{fig_walkinghood}).
%
%real cities. Furthermore, to add to the diversity of the results presented in this section, three real street networks are considered with this model: La Plata which portrays a complex gridiron like structure with diagonals (see Fig. \ref{fig_walkinghood}), Bracknell a new town, which portrays more of a tree like structure due to its planned implementation of cul-de-sacs, and London which shows an organic less planned structure shaped through years of development.
%
Fig. \ref{fig:competitorsSeed} shows the evaluation of the different statistics for varying levels of randomisation/deformation represented by $p \in [0,1]$. %To highlight the relative differences between changing values of $p$, Fig. \ref{fig:competitorsSeed} uses a different range of values for each panel. 
The expected behaviour is that as $p$ increases from $p=0$ (i.e. randomising the original city street network), the respective statistics should highlight a decrease in regularity and thus an increase in diversity.

 %In the case of \wes statistics, which portray very similar patterns for each city (results for \wes are similar to \wesb  but not shown due to space limitations, see App.), 
 
The result shows the \wesb statistic display a continued increase in their magnitude and thus correctly detecting a decrease in regularity. However, for larger values of $p$ ($\geq 0.8$) the statistics saturate and the values start to plateau as expected, (although not present here, an inverted U shape could also be present depending on the starting city network). \wes which shows similar results as \wesb are not shown due to space limitations.%, see App.} %, the larger proportion of randomised edges w.r.t. original roads could also lead a fully randomised structure and a potential inverted U shape as well). 

Regarding the alternative methods, Meshedness Coefficient is unable to detect any difference between the more ordered structure when $p=0$ 
and the more random structure when $p$ is larger. This is due to the fact that Meshedness is a function of the number of nodes and edges in a street-network, which in the case of this random seed network model are both held constant, which %does not change the value of meshedness and 
indicates a limitation of this measure.
For organic ratio, strong differences can be observed between the behaviour of the seed networks. Most notably, as the rate of randomisation increases, London and Bracknell show decreasing values in organic ratio, whereas for La Plata this statistic increases. While this measure clearly captures the change from this randomisation it does not do this consistently.
Regarding orientation entropy, the results are reasonably consistent, suggesting that this measure can capture the underlying spatial structure and its subsequent randomisation in both London and La Plata. However, for the case of Bracknell, the signal may not be as clear as the other two cases, as evidenced by the large overlap in the box-plots for a wide range of large values of $p$. 

% Regarding orientation entropy, a reasonable performance is observed indicating that this measure is able to capture the underlying structure and subsequent randomisation across London and La Plata. However, in Bracknell, Orientation seems to struggle with the precision of the values as several individual values can spread above or below the orientation value seen in the non-randomized Bracknell regardless of the intensity of the randomisation ($p$). 

The results from both the grid model and the randomised city model have shown that the \we statistics follow a expected behaviour when aiming to characterise the regularity of the street network structure. % of street-networks. 
On the other hand, other metrics show limitations in at least one of the synthetic model experiments. Specifically, Meshedness show no systematic response to changes in randomisation intensity ($p$) in Fig. \ref{fig:competitorsSeed} and orientation in Fig. \ref{fig:competitorsGrid}, while Organic Ratio exhibits a potentially conflicting relationship with increasing randomisation, as illustrated Fig. \ref{fig:competitorsSeed}.

%On the other hand, although other metrics such as organic ratio  behave somewhat close to a desired behaviour, they did show some limitations in at least one of the synthetic model experiments, i.e. Meshedness and  appear to show minimum or zero adaptation towards changes in the level of randomisation ($p$) considered, or the measures showed conflicting relations with the increase of randomisation as Organic Ratio shows in Fig. \ref{fig:competitorsSeed}. 
% \textcolor{red}{Finally, a counter intuitive observation is found in the value of \wesb for La Plata at $p=0$, with La Plata having a slightly larger value %($0.3970$) 
% than London %($0.3808$) (this result did not occur for \wes)
% . 
% The value for La Plata has been inflated due to the initial encoding of several roundabouts with a large number of nodes. %Thus a simplified encoding of La Plata would have lead to the lower \wesb value of $0.3459$ (see App. for details).
% `}
%London:                      0.3808461154405466
%LaPlata:                      0.3970577269125685
%LaPlata (simplify):     0.34590213182880447

\subsection{\we in the classification of planned cities}\label{sec.results.logistic}

The previous sections have focused on demonstrating the behaviour of the \we statistics as well as providing intuition and contrast with additional alternative measures in the context of synthetic street-network data. This section focuses instead on a real-world application using the newly created and manually curated dataset of street-networks that consists of $129$ cities of the UK and France and with curated labels  ``More Planned'' (purpose-built post-war new towns) and ``Less Planned'' (historic, pre-war cities), see details in Sec.~\ref{sec:dataset}. The task considered in this application is to employ a logistic regression for the classification of cities according to their planned and less planned labels and establish what individual and joint combination of these statistics provide the best complementary performance in the classification of planned cities via a best subset variable selection procedure in terms the models AIC. The results are given in Table \ref{tab.logisticResults}.

\begin{table}[tb!]
\footnotesize
\centering
\begin{tabular}{|c|p{1.2cm}|c|c|c|c|c|c|c|c|c|c|c|c|c|c|c|c|p{0.7cm}|}
\hline
& & \multicolumn{7}{c|}{United Kingdom} & \multicolumn{7}{c|}{France} \\ 
\hline
\begin{minipage}{1cm}
\wkh 
\\ Variant
\end{minipage}
&
\begin{minipage}{0.9cm}
Number \\ of \\ Variables 
\end{minipage}
& 
\rotatebox[origin=c]{90}{Wkh-800-Avg Nodes}
&
\rotatebox[origin=c]{90}{log(Nodes)}
&
\rotatebox[origin=c]{90}{Meshedness}
&
\rotatebox[origin=c]{90}{Organic}
&
\rotatebox[origin=c]{90}{Orientation}
&
\rotatebox[origin=c]{90}{\we}
&
AIC
& 
\rotatebox[origin=c]{90}{Wkh-800-Avg Nodes}
&
\rotatebox[origin=c]{90}{log(Nodes)}
&
\rotatebox[origin=c]{90}{Meshedness}
&
\rotatebox[origin=c]{90}{Organic}
&
\rotatebox[origin=c]{90}{Orientation}
&
\rotatebox[origin=c]{90}{\we}
& 
AIC 
\\ \hline
Non-Bounded & 1  & \xmark & \xmark & \xmark & \xmark & \xmark & \cmark & 33.40  & \xmark & \xmark & \xmark & \xmark & \xmark & \cmark & 37.65 \\ \hline
Non-Bounded & 2  & \cmark & \xmark & \xmark & \xmark & \xmark & \cmark & 23.67  & \xmark & \xmark & \cmark & \xmark & \xmark & \cmark & {\bf 25.1 } \\ \hline
Non-Bounded & 3  & \cmark & \xmark & \cmark & \xmark & \xmark & \cmark & 22.58  & \cmark & \xmark & \cmark & \xmark & \xmark & \cmark & 25.96 \\ \hline
Non-Bounded & 4  & \cmark & \xmark & \cmark & \cmark & \xmark & \cmark & {\bf 19.70}  & \cmark & \xmark & \cmark & \cmark & \xmark & \cmark & 27.17 \\ \hline
Non-Bounded & 5  & \cmark & \xmark & \cmark & \cmark & \cmark & \cmark & 20.54  & \xmark & \cmark & \cmark & \cmark & \cmark & \cmark & 28.65 \\ \hline
Non-Bounded & 6  & \cmark & \cmark & \cmark & \cmark & \cmark & \cmark & 22.54  & \cmark & \cmark & \cmark & \cmark & \cmark & \cmark & 30.32 \\ \hline
\hline
Bounded & 1  & \xmark & \xmark & \xmark & \xmark & \xmark & \cmark & 28.30  & \xmark & \xmark & \cmark & \xmark & \xmark & \xmark & 38.59\\ \hline
Bounded & 2  & \cmark & \xmark & \xmark & \xmark & \xmark & \cmark & 21.03 & \xmark & \cmark & \cmark & \xmark & \xmark & \xmark & {\bf 26.66} \\ \hline
Bounded & 3  & \xmark & \cmark & \cmark & \xmark & \xmark & \cmark & 19.96 & \xmark & \cmark & \cmark & \xmark & \xmark & \cmark & 27.07 \\ \hline
Bounded & 4  & \cmark & \xmark & \cmark & \cmark & \xmark & \cmark & {\bf 18.75} & \xmark & \cmark & \cmark & \cmark & \xmark & \cmark & 28.14 \\ \hline
Bounded & 5  & \cmark & \xmark & \cmark & \cmark & \cmark & \cmark & 20.0 & \xmark & \cmark & \cmark & \cmark & \cmark & \cmark & 29.52 \\ \hline
Bounded & 6  & \cmark & \cmark & \cmark & \cmark & \cmark & \cmark & 22.0 & \cmark & \cmark & \cmark & \cmark & \cmark & \cmark & 31.14 \\ \hline
\end{tabular}
% checked and updated october 26
\caption{Variables selected via best subset selection based on the AIC of the logistic regression for the classification of cities in UK and France between ``Planned'' and ``Less Planned''. %Note that %%in addition to the \we statistics and previous street-network characterisation statistics,
%the control variables Wkh-800-Avg Nodes and log(Nodes) are used. 
The top panel for \wes while the bottom considers \wesb.}
\label{tab.logisticResults}
\end{table}

%for the UK cities and for the French cities separately, as the French cities are used in this study as an independent dataset to test the proposed %\we 
%statistics. Furthermore, in order to show that the proposed \we statistics capture additional information to the node density of the walkinghoods or the overall street-network, two control variables are added; \textit{log(Nodes)}, controls the size effect of a graph, and \textit{Wkh-800-Avg Nodes} which controls walkinghood node density as described in Sec. \ref{sec.classification_exp_design}.

%Contrary to previous results, \wes shows a difference in performance to \wesb; i.e. 
\wes is in all cases, the best performing model for each individual variable subset size in both UK and French cities,  including  the best overall performing model in the UK (4 variables - \wes, Meshedness, Organic and Wkh-800-Avg Nodes); and in France (2 variables- \wes, Meshedness%, Organic and Wkh-800-Avg Nodes
). %On the other hand
For the bounded case, \wesb is present in all best variable subset models of the UK, but it is not present on the best models with one or two variables in France%, the latter being the best performing model for France with variables Meshedness and log-Nodes
. Nonetheless, it should be noted that the second overall best performing model with three variables contain \wesb with an AIC of $27.07$, which is a small reduction in performance from the best one that has an AIC of $26.66$, specially considering there is a small loss of information in the binning procedure in \wesb.
% This small decrease in performance from ($26.66$) %} 
%of the bounded \wesb for France is not entirely unexpected due to some loss of information in the binning procedure. However, as this particular dataset was created by extracting all cities using a 4km x 4km bounding box, selecting \wes over \wesb could be more appropriate, given that the robustness offered by \wesb might not be needed.

With respect to the remaining variables, on the one hand, the Meshedness coefficient is selected in most cases and is included in the best overall performing models in both the UK and France, thus showing a large degree of complementarity with the other statistics and in particular with the \we statistics. %It can be seen that Meshedness and the respective \we statistics are, in all but one case, the firsts two street-network characterisation measures that are jointly selected before the addition of Organic Ratio or Orientation entropy.
The results for Organic Ratio is more mixed as it mostly appears in models containing 4 or more variables and not being present in the best overall model in France. Lastly, information provided by Orientation Entropy to differentiate between the historic cities (less planned) and the purpose built new towns (more planned) seems to either be not discriminatory or is better captured by the other statistics considered including the control variables.

Lastly, best subset selection is repeated again but excluding the control variables \textit{Wkh-800-Avg Nodes} and \textit{log(Nodes)}, (results shown in appendix \ref{append.logistic} due to space limitations). The results further strengthen the discriminatory contribution of \wes and \wesb as they are selected across almost all subset sizes with only 1 exception each. France (1 variable) for \wesb,  and UK (2 variables) for \wes. More importantly, both \wes and \wesb appear in the best overall performing models in both countries. %Without the control variables, Meshedness and Orientation entropy now have differential performance between the UK and French cities.

In summary the consistent selection of of \wes and \wesb highlight their effectiveness and robustness as useful measures for classifying urban street-networks as more or less planned.
% in Table \ref{tab.logisticResults} show that both \we statistics generalise well and retain their discriminative capacity for cities in both UK and France. 
%The results also 
%highlight the effectiveness and robustness of \wes and \wesb as useful measures for classifying urban street-networks as more or less planned, %(under the new towns policy proposed after the war),
%especially when used in combination with established street-network indicators.
Furthermore, results also show the information capture is complementary with some other measures of urban structure. The lowest AIC models with control variables for the UK%(from Table \ref{tab.logisticResults})
, reach in-sample accuracies of $98.28$\% (regardless of the \we statistic considered), while for French cities $94.37$\% for the model including \wes. %Furthermore, it should be noted that the satisfactory performance seen for the proposed \we statistics is obtained even when controlling for a tailored set of variables; as the results for this experiment without controlling for street network size (log(nodes)) or average number of nodes in the walkinghoods (Wkh-800-Avg Nodes - SI Table \ref{tab.logisticResults_no_confund}), show that \wes and \wesb are the statistics that are most consistently being selected regardless of what dataset UK/France was being considered. Furthermore, when the control variables are not present the overall performance of Meshedness decreases in favour of the organic ratio.

%Finally, as mentioned in Sec. \ref{sec.wkhe}, in the process of developing the bounded variant \wesb, another normalised version of \we was considered which used conditional entropy. Results for this variant can be found in appendix~\ref{appendixCondEntropy} for UK cities only %(French cities were only used after \wes and \wesb were concluded).

\subsubsection{\we graphlets contribution in UK \& French cities}

\begin{figure}[!th] %[htb!]
\centering
% \begin{tabular}{@{}c@{}c@{}}
% &  \hspace{0.2cm}
% \textbf{UK} \hspace{6cm} \textbf{France} \\
% \rotatebox[origin=l]{90}{\mbox{\footnotesize \hspace{1.2cm} \wesb }}
% \hspace{0.01cm}
% & \includegraphics[width=.98\textwidth,clip, trim = 0 0 0 8cm]{newGraphletBoxPlots/combinedImage.pdf} 
% \\
% \end{tabular}

\begin{tabular}{@{}c@{}c@{}c@{}}
&  
\textbf{UK} & \textbf{France} \\
\rotatebox[origin=l]{90}{\mbox{\footnotesize \hspace{1.2cm} \wesb }}
\hspace{0.01cm}
& \includegraphics[width=.48\textwidth]{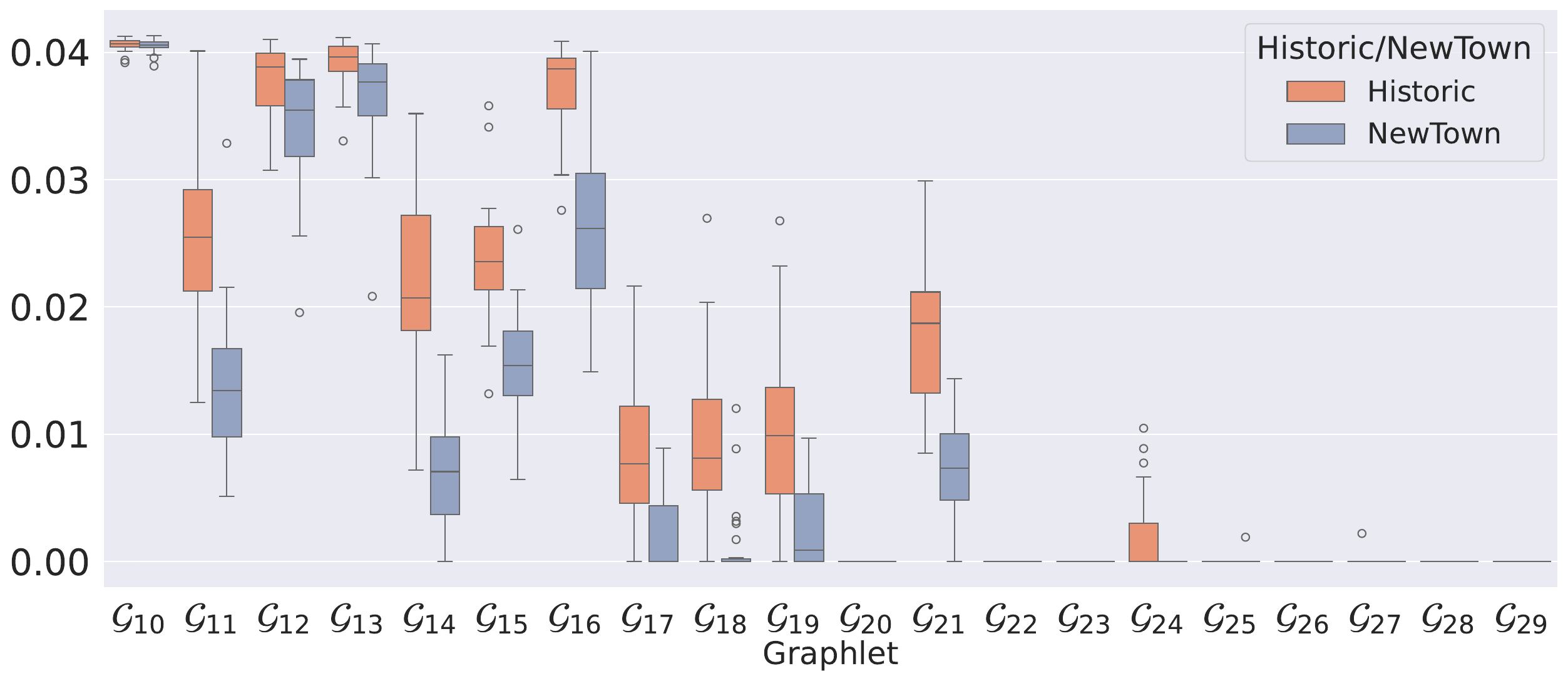} 
& \includegraphics[width=.48\textwidth]{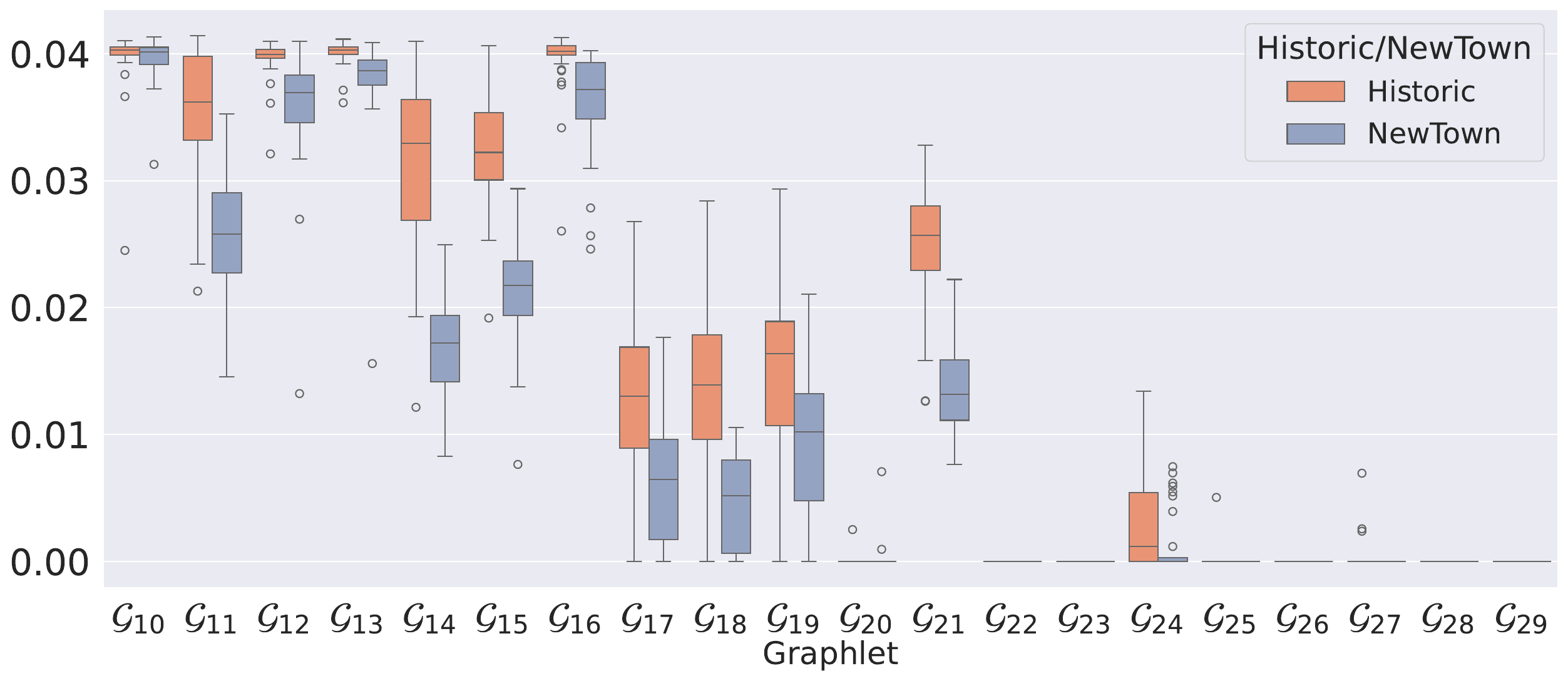} 
\\
\end{tabular}
\vspace{-0.5cm}
\caption{Contribution from graphlets on 5 nodes for planned and less planned cities in the UK (left) and France (right) to \wesb. Similar results seen for \wes (see App.).}
\label{fig.boxplot_by_graphlet}
\end{figure}

The \we statistics are based on the occurrence of the small subgraph configurations, however, it is not clear how these contribute to the overall statistic in real-world cities, nor to the differentiation of less planned and more planned cities. Thus, to provide an intuition, the corresponding contributions of these configurations to \wesb are shown in Fig. \ref{fig.boxplot_by_graphlet} (similar results are seen for \wes).% for both the UK and French cities.

%The \we statistics are based on the occurrence of the %small street-network 
%subgraph configurations and the results of previous sections as well as  from the classification task show the high capability of the proposed statistics in detecting differences in the regularity of street-networks. However, it is not clear how different subgraph configurations  %small network configuration 
%contributes to the overall statistic in real-world cities, nor to the differentiation of less planned (Historic) and more planned (New Town) %historic vs New Town 
%street-networks. Therefore, in order to provide an intuition into the overall small configuration make-up of real-world streets, the corresponding contributions of these configurations to both \wes and \wesb are shown in Fig. \ref{fig.boxplot_by_graphlet} for both the UK and French cities.

%Clear structural differences in graphlet contributions between historic and post-war planned new towns are seen. 
Overall, historic cities display consistently higher values than planned new towns across all graphlets that appear in both, highlighting their richer spatial configuration diversity. Both historic and planned new towns show very high contributions for %linear structures such as $G_{9}$ and $G_{10}$, 
square-grid structures such as $G_{16}$, and triangular-grid structures such as $G_{12}$ and $G_{13}$, suggesting these graphlets represent universal road subgraph patterns, albeit patterns which have a large diverse occurrence frequency within different sectors of a city. Some graphlets, such as $G_{22}$ and $G_{23}$, are almost entirely absent, indicating that these structures may be too complex to occur in any city or that they occur in a perfectly homogenous pattern, although some of the more dense configurations are more likely to appear in the historic towns rather than the new more planned ones (e.g. $G_{27}$). Previous research has characterized urban street networks by the relative proportions of cul-de-sacs, three-way junctions, and four-way junctions\citep{boeing2018multi}, but has not accounted for more complex subgraph configurations as shown here. 

Interestingly, historic cities, which are less planned, exhibit a much larger contribution and especially diversity in the occurrence of the trapezoid-like $G_{24}$ configuration than new towns. And the hourglass-like $G_{18}$ occurs in French cities both historic and new, but rarely in UK new towns. It is possible that the prevalence of this pattern may stem from the introduction of Boulevards in Paris, though further %longitudinal 
research is needed to validate this explanation. This divergence underscores how the organic evolutionary process of historic cities potentially generate more varied configurations, whereas post-war new towns constrain such variety, resulting in a more regular and potentially reduced spatial configuration diversity.

\vspace{-0.5cm}
\section{Conclusion}\label{sec.conc}

By combining principles from urban planning (walkinghood), network science (graphlet), and complexity theory (entropy), this work proposed \wes and its bounded variant, \wesb, as novel metrics of street-networks regularity at the neighbourhood scale. 
The \we statistics are validated via two synthetic models, a real-world application and comparisons to three statistics from the literature, Organic Ratio, Meshedness and Orientation entropy. On the perfect grid synthetic model the \we statistics correctly track the changes of regularity as the grid deforms by the inclusion of alleyways decreasing its regularity and then tracking the increase in regularity as all alleyways are added. Similarly, on the randomised city network model, the \we statistics track the decrease in regularity as the real networks deformed by the rewiring of streets. The alternative statistics however, all showed some degree of inconsistency. Orientation entropy and Meshedness, show a mixed performance; performing as expected in one scenario but not the other. Organic ratio on the other hand performed as expected to an extent. In the second synthetic experiment, the trend of the statistic for London and Bracknell was contrary to the one in La Plata.

In the real-world application, this work contributes with the first reasonably sized curated street-network dataset with 58 UK cities and 71 French cities classified by historical planning status. Best-subset logistic regression for distinguishing planned `new towns' from  historic cities, using three alternative metrics and two control variables shows that \wes is consistently selected in the best performing models in both countries. \wesb is selected in the best overall model for the UK and remains competitive in France. When control variables are excluded, both \wes and \wesb are selected in the best performing models for both countries, with \wes also providing the best single-variable model with or without control variables.

Overall the contributions and implications are fourfold. First, the \we statistics provide practitioners with a reliable and interpretable metric for characterising urban form over time, allowing questions such as ``Were planned cities more or less regular in the past?'' and ``How street regularity relate to various social, economic and health outcomes in cities?''. Second, a new manually curated street network dataset encompassing two countries and with Planned new towns and less-planned historic cities labels. Third, the first comparative classification analysis of graphlet metrics and established structural measures in street networks. %, moving beyond simple network statistics~\citep{boeing2018multi} towards more complex meso-structure measurements. 
Fourthly, two novel synthetic benchmarks to explore the efficacy of street network measures.
 
Lastly, some limitations remain. First,
%the empirical analysis relies on a binary classification of cities as either more or less planned, whereas in reality, cities lives in a spectrum of plannedness. Second, 
the empirical study focused on UK and French cities, which limits generalisability of findings to other geographic and planning contexts. Future research should extend this approach to different geographical contexts like Hong Kong or Singapore whose new towns are mainly high-rise and its layout more tree-like, but also linking street-network regularity to social outcomes such as; active travel~\citep{frank2005linking}, spatial navigation abilities~\citep{coutrot2022entropy}; housing prices~\citep{law2019take} and/or social-spatial segregation in cities~\citep{reardon2004measures, netto2015segregated}, etc. Second, although users can specify their own walkinghood radius, the method currently uses a fixed radius which might be appropriate for the historic core of European cities but less so for more car-dependent American cities where driving-time is likely more important. %Furthermore, we believe the usage of all graphlets of size 5 may not be necessary, particularly the line-like graphlets $G_9$ and $G_{10}$, as their presence seems to be ubiquitous within street-networks.  

\textbf{Data Availability Statement: }%\label{data-availability-statement}
Data to be made available at \url{https://github.com/booboo18/WalkinghoodEntropy/}.
\vspace{-0.5cm}

\textbf{Generative AI Use:}  Microsoft Copilot (GPT-6) assisted with minor copy-editing.

\vspace{-0.5cm}

%\phantomsection\label{supplementary-material}
%\bigskip

%\begin{center}

%{\large\bf SUPPLEMENTARY MATERIAL}

%\end{center}

%\begin{description}
%\item[Title:]
%Brief description. (file type)
%\item[R-package for MYNEW routine:]
%R-package MYNEW containing code to perform the diagnostic methods
%described in the article. The package also contains all datasets used as
%examples in the article. (GNU zipped tar file)
%\item[HIV data set:]
%Data set used in the illustration of MYNEW method in
%Section~\ref{sec-verify} (.txt file).
%\end{description}

\setlength{\bibsep}{0.0pt} 
\bibliography{sample.bib}

\appendix
\clearpage
%%%%%%%%%%%%%%%%%%%%%%%%%%%%%%%%%%  CHECKED %%%%%%%%%%%%%%%%%%%%%%%%%%%%%%%%%%%%%%%%%%%%%%%%%%%
%%%%%%%%%%%%%%%%%%%%%%%%%%%%%%%%%%  CHECKED %%%%%%%%%%%%%%%%%%%%%%%%%%%%%%%%%%%%%%%%%%%%%%%%%%%
%%%%%%%%%%%%%%%%%%%%%%%%%%%%%%%%%%  CHECKED %%%%%%%%%%%%%%%%%%%%%%%%%%%%%%%%%%%%%%%%%%%%%%%%%%%
%%%%%%%%%%%%%%%%%%%%%%%%%%%%%%%%%%  CHECKED %%%%%%%%%%%%%%%%%%%%%%%%%%%%%%%%%%%%%%%%%%%%%%%%%%%
%%%%%%%%%%%%%%%%%%%%%%%%%%%%%%%%%%  CHECKED %%%%%%%%%%%%%%%%%%%%%%%%%%%%%%%%%%%%%%%%%%%%%%%%%%%
%%%%%%%%%%%%%%%%%%%%%%%%%%%%%%%%%%  CHECKED %%%%%%%%%%%%%%%%%%%%%%%%%%%%%%%%%%%%%%%%%%%%%%%%%%%
%%%%%%%%%%%%%%%%%%%%%%%%%%%%%%%%%%  CHECKED %%%%%%%%%%%%%%%%%%%%%%%%%%%%%%%%%%%%%%%%%%%%%%%%%%%
%%%%%%%%%%%%%%%%%%%%%%%%%%%%%%%%%%  CHECKED %%%%%%%%%%%%%%%%%%%%%%%%%%%%%%%%%%%%%%%%%%%%%%%%%%%
%%%%%%%%%%%%%%%%%%%%%%%%%%%%%%%%%%  CHECKED %%%%%%%%%%%%%%%%%%%%%%%%%%%%%%%%%%%%%%%%%%%%%%%%%%%
%%%%%%%%%%%%%%%%%%%%%%%%%%%%%%%%%%  CHECKED %%%%%%%%%%%%%%%%%%%%%%%%%%%%%%%%%%%%%%%%%%%%%%%%%%%
%%%%%%%%%%%%%%%%%%%%%%%%%%%%%%%%%%  CHECKED %%%%%%%%%%%%%%%%%%%%%%%%%%%%%%%%%%%%%%%%%%%%%%%%%%%
%%%%%%%%%%%%%%%%%%%%%%%%%%%%%%%%%%  CHECKED %%%%%%%%%%%%%%%%%%%%%%%%%%%%%%%%%%%%%%%%%%%%%%%%%%%
\section{About data collection}

The following additional notes regarding the selection and labelling of cities were taken into consideration:
\begin{itemize}
\tightlist
    \item  For the 30 most populated cities in the UK in 1523~\citep{Hoskins2014-yd} has estimated the population of these cities based on subsidies. The list of cities can also be found also here \url{https://en.wikipedia.org/wiki/List_of_towns_and_cities_in_England_by_historical_population} %28 of the 30 most populated cities in the UK in 1523 have been included. Two have been excluded as their historic core is small relative to its context.

    \item For the 39 most populated cities in France in 1600. We chose the most populous cities in France that ranked among the top 149 in Europe in the year 1600. \url{https://fr.wikipedia.org/wiki/Population_des_villes_européennes_vers_1600} contains a reference for this list of cities.
    
    \item In the future, a more systematic approach would involve selecting cities that have consistently maintained large populations over time, rather than relying on a single historical source and reference from just one time period.
\end{itemize}
%}

The following additional notes regarding validation of the labels were considered:
\begin{itemize}
\tightlist
    \item New towns were cross-checked with historical map of areas in the UK via survey maps from Ordnance Survey Historic collection, dating between 1920 and 1950. The historic UK maps have been accessed via Edina Digimap platform. For more information please see \url{https://digimap.edina.ac.uk/roam/map/historic}.
    
    \item New towns were cross-checked with historical map of areas in the France via France Official Geoportail \url{https://www.geoportail.gouv.fr/carte} historic aerial photos in 1960-65. The historic aerial photos of France have been accessed via Geamap. For more information please see \url{https://www.geamap.com/en/france}.

\end{itemize}

\subsection{List of planned and less-planned towns in the UK}

\begin{table}[H]
\begin{tabular}{|l|l|l|l|l|}
\hline
Boston                                                       & Bristol   & \begin{tabular}[c]{@{}l@{}}Bury \\ St Edmunds\end{tabular} & Cambridge  & Canterbury                                                \\ \hline
Colchester                                                   & Coventry  & Exeter                                                     & Gloucester & \begin{tabular}[c]{@{}l@{}}Great \\ Yarmouth\end{tabular} \\ \hline
\begin{minipage}{1.0cm}
\vspace{1mm}

Hadleigh, Suffolk$^{*}$

\vspace{1mm}
\end{minipage}

%\begin{tabular}[c]{@{}l@{}}$Hadleigh,$ \\ $Suffolk^{*}$\end{tabular} 
& Hereford  & Hull                                                       & Ipswich    & King's Lynn                                               \\ \hline
Lavenham$^{*}$                                                     & Leicester & Lincoln                                                    & London     & Newcastle                                                 \\ \hline
Norwich                                                      & Oxford    & Reading                                                    & Salisbury  & Shrewsbury                                                \\ \hline
Southampton                                                  & Totnes    & Wisbech                                                    & Worcester  & York                                                      \\ \hline
\end{tabular}
\caption{Old towns in the UK}
\label{tab:Old_UK}
\end{table}

\begin{table}[H]
\begin{tabular}{|l|l|l|l|l|}
\hline
Antrim                                                     & $Ballymena^{**}$                                                          & Basildon                                                          & Bracknell                                                     & Corby                                                             \\ \hline
Craigavon                                                  & Cumbernauld                                                          & Cwmbran                                                           & Dawley                                                        & $Derry^{**}$                                                              \\ \hline
East Kilbride                                              & \begin{tabular}[c]{@{}l@{}}Euxton,\\ central lancashire\end{tabular} & Glenrothes                                                        & Harlow                                                        & Hatfield                                                          \\ \hline
\begin{tabular}[c]{@{}l@{}}Hemel \\ Hempstead\end{tabular} & Irvine                                                               & \begin{tabular}[c]{@{}l@{}}Letchworth \\ Garden City\end{tabular} & Livingston                                                    & \begin{tabular}[c]{@{}l@{}}Lumbertubs,\\ Northampton\end{tabular} \\ \hline
Milton Keynes                                              & Newton Aycliffe                                                      & Newtown$^{**}$                                                            & \begin{tabular}[c]{@{}l@{}}Orton,\\ Peterborough\end{tabular} & Peterlee                                                          \\ \hline
Poundbury$^{***}$                                                  & Redditch                                                             & \begin{tabular}[c]{@{}l@{}}Runcorn \\ Shopping city\end{tabular}  & Skelmersdale                                                  & \begin{tabular}[c]{@{}l@{}}Southgate,\\ Crawley\end{tabular}      \\ \hline
Stevenage                                                  & Telford                                                              & Warrington$^{**}$                                                        & \begin{tabular}[c]{@{}l@{}}Washington \\ Tyne\end{tabular}    & \begin{tabular}[c]{@{}l@{}}Welwyn \\ Garden City\end{tabular}     \\ \hline
\end{tabular}
\caption{New towns in the UK}
\label{tab:New_UK}
\end{table}
\begin{footnotesize}
\noindent * Remove due to lack of nodes (n<500)\\
** Remove as it contains historic centres\\
*** Remove as it is not stipulated in new town policies
\end{footnotesize}

\begin{figure*}[htbp]
\begin{tabular}{p{0.23\columnwidth}p{0.23\columnwidth}p{0.23\columnwidth}p{0.23\columnwidth}p{0.23\columnwidth}}
\includegraphics[width=0.23\columnwidth]{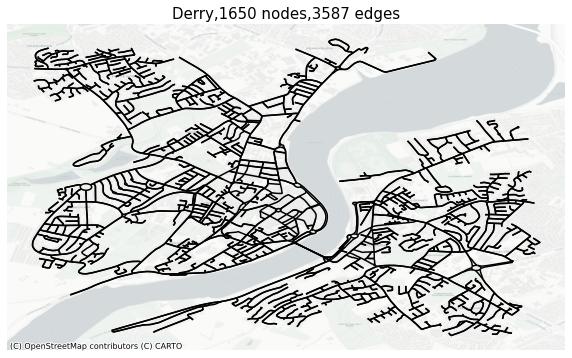}&
\includegraphics[width=0.23\columnwidth]{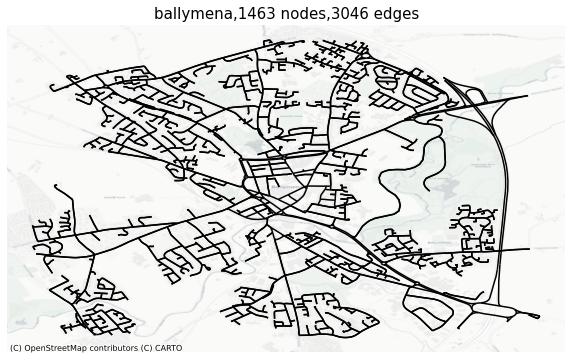}&
\includegraphics[width=0.23\columnwidth]{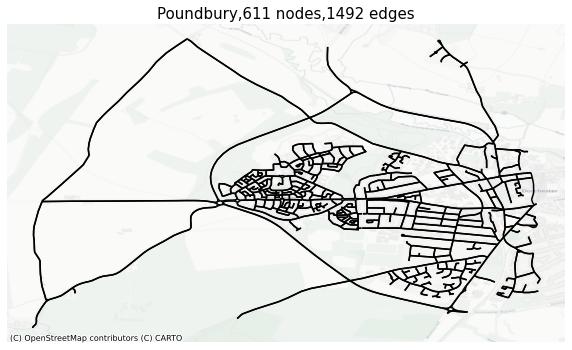}&
\includegraphics[width=0.23\columnwidth]{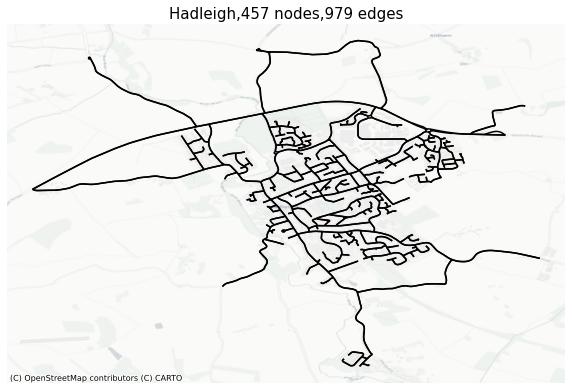}&
\end{tabular}
\caption{Examples of towns that had been excluded. From left to right: Derry and Ballymena in Northern Ireland which were new towns designated that had a large area of an urbanised historic core, Poundbury which was a recent new town built through the New Urbanist principles that were not built as part of the New Towns Policies in 1964-1970 and Hadleigh which did not have enough nodes ($n<500$). \label{fig:teaser}}
\end{figure*}

\subsection{planned and less-planned towns in France}

\begin{table}[H]
\begin{tabular}{|l|l|l|l|l|}
\hline
Aix-en-provence & Alencon     & Amiens       & Angers     & Arles     \\ \hline
Arras           & Besancon    & Blois        & Bordeaux   & Bourges   \\ \hline
Caen            & Cambrai     & Chambery     & Chateaudun & Dunkerque \\ \hline
Grenoble        & La Rochelle & Lille        & Lyon       & Marseille \\ \hline
Metz            & Montauban   & Montpellier  & Nancy      & Nantes    \\ \hline
Nimes           & Orleans     & Paris        & Poitiers   & Rennes    \\ \hline
Rouen           & Saint-Malo  & Saumur       & Strasbourg & Toulon    \\ \hline
Toulouse        & Tours       & Valenciennes & Vitre      &           \\ \hline
\end{tabular}
\caption{Old towns in France}
\label{tab:Old_France}
\end{table}

%\begin{table}[H]
%\footnotesize
\begin{longtable}{|l||l|l|l|l|}
\hline
\textbf{Regions} & \multicolumn{4}{l|}{\textbf{Newtowns}} \\ \hline
Cergy-Pontoise & \multicolumn{1}{l|}{cergy} & \multicolumn{1}{l|}{courdimanche} & \multicolumn{1}{l|}{eragny$^{**}$} & jouy-le-moutier \\ \hline
 & \multicolumn{1}{l|}{menucourt$^{*}$} & \multicolumn{1}{l|}{\begin{tabular}[c]{@{}l@{}}neuville-\\ sur-oise\end{tabular}} & \multicolumn{1}{l|}{osny$^{**}$} & pontoise$^{**}$ \\ \hline
 & \multicolumn{1}{l|}{puiseux-pontoise$^{**}$} & \multicolumn{1}{l|}{vaureal} & \multicolumn{2}{l|}{
% \begin{tabular}[c]{@{}l@{}}
 saint-ouen %\\ 
 l'aumone$^{**}$
% \end{tabular}
 } 
 \\ \hline
Evry & \multicolumn{1}{l|}{bondoufle} & \multicolumn{1}{l|}{courcouronnes} & \multicolumn{1}{l|}{\begin{tabular}[c]{@{}l@{}}Gare d'Evry \\ Val de Seine\end{tabular}} & ris-orangis$^{**}$ \\ \hline
Marne-la-vallee & 
 \multicolumn{1}{l|}{serris} 
& \multicolumn{1}{l|}{chessy$^{*}$} & \multicolumn{1}{l|}{coupvray$^{**}$} & magny-le-hongre \\ \hline
 & 
\multicolumn{1}{l|}{\begin{tabular}[c]{@{}l@{}}bailly-\\ romainvilliers\end{tabular}} 
 & \multicolumn{1}{l|}{\begin{tabular}[c]{@{}l@{}}bussy-saint-\\ georges\end{tabular}} & \multicolumn{1}{l|}{\begin{tabular}[c]{@{}l@{}}bussy-\\ saint-martin\end{tabular}} & \begin{tabular}[c]{@{}l@{}}chanteloup-\\ en-brie\end{tabular} \\ \hline
 & \multicolumn{1}{l|}{collegien} & 
 \multicolumn{1}{l|}{noisy-le-grand$^{**}$} 
 & \multicolumn{1}{l|}{ferrieres-en-brie$^{*}$} & gouvernes \\ \hline
 & \multicolumn{1}{l|}{guermantes} & \multicolumn{1}{l|}{jossigny$^{*}$} & \multicolumn{1}{l|}{lagny-sur-marne$^{**}$} & montevrain \\ \hline
 & \multicolumn{1}{l|}{
 \begin{minipage}{2.75cm}
 \vspace{1mm}
 
 saint-thibault-des-vignes$^{**}$
 
 \vspace{1mm}
 \end{minipage}
 %\begin{tabular}[c]{@{}l@{}}$saint-thibault-$\\ $des-vignes^{**}$\end{tabular}
 } & \multicolumn{1}{l|}{bry-sur-marne$^{**}$} & 
 \multicolumn{1}{l|}{
\begin{minipage}{2.75cm} 
\vspace{1mm}

 conches-sur-gondoire$^{**}$
 
\vspace{1mm}
 \end{minipage}
 }
 & 
\begin{minipage}{2cm}
\vspace{1mm}

villiers-sur-marne$^{**}$

\vspace{1mm}
\end{minipage}
% \begin{tabular}[c]{@{}l@{}}$villiers-$\\ $sur-marne^{**}$\end{tabular} 
 \\ \hline
 & \multicolumn{1}{l|}{champs-sur-marne} & \multicolumn{1}{l|}{emerainville$^{**}$} & \multicolumn{1}{l|}{lognes} & noisiel \\ \hline
 & \multicolumn{2}{l|}{
%\begin{minipage}{2cm} 
%\vspace{1mm}

Torcy, Seine-et-Marne$^{**}$

%\vspace{1mm}
%\end{minipage} 
% \begin{tabular}[c]{@{}l@{}}$Torcy,$ \\ $Seine-et-Marne^{**}$\end{tabular}
} & \multicolumn{1}{l|}{} &  \\ \hline
\begin{tabular}[c]{@{}l@{}}Saint-Quentin-\\ en-Yvelines\end{tabular} & \multicolumn{1}{l|}{elancourt} & \multicolumn{1}{l|}{guyancourt} & \multicolumn{1}{l|}{la verriere} & \begin{tabular}[c]{@{}l@{}}montigny-\\ le-bretonneux\end{tabular} \\ \hline
 & \multicolumn{2}{l|}{Magny-les-Hameaux, yvelines$^{**}$}%, Rue Henri Fraigneau, Rambouillet, yvelines 
 & trappes & \\ \hline
Senart & 
\multicolumn{1}{l|}{cesson} 
& 
\multicolumn{1}{l|}{combs-la-ville$^{**}$} 
& 
 vert-saint-denis 
& 
moissy-cramayel 
\\ \hline
 & 
 \multicolumn{1}{l|}{nandy$^{*}$} 
 & 
 \multicolumn{1}{l|}{reau$^{*}$} 
 & 
 \multicolumn{1}{l|}{\begin{tabular}[c]{@{}l@{}}savigny-\\ le-temple\end{tabular}} 
 & 
\multicolumn{1}{l|}{\begin{tabular}[c]{@{}l@{}}Lieusaint,\\ seine-et-marne\end{tabular}} 
 \\ \hline
 & \multicolumn{2}{l|}{
% \begin{tabular}[c]{@{}l@{}}
 Saint-pierre-du-perray, %\\ 
 Senart
% \end{tabular}
} & tigery$^{*}$ &  \\ \hline
\caption{New towns in France
%\\\noindent 
(*Removed due to lack of nodes (n<500); 
**Removed as it contains historic centres;
***Removed as it is not stipulated in new town policies)}
\label{tab:New_France}
\end{longtable}
%\end{table}
%\begin{footnotesize}
%\end{footnotesize}

%%%%%%%%%%%%%%%%%%%%%%%%%%%%%%%%%%%%%%%%%%%%%%%%%%%%%%%%%%%%%%%%%%%%%%%%%%%%%%%%%%%%%
\section{Encoding or representation of city level data}

%\subsection{Simplified Encoding of La Plata Street Network}
%\textcolor{red}{
%From the results shown in Fig. \ref{fig:competitorsSeed}. It is noted that for $p=0$ (originally coded street-networks), the values of the \wesb is slightly larger for La Plata %(0.3970) 
%than London %(0.3808)
%, and although this does not alter the results of the experiment, it does leave a question open: why is the value of La Plata larger than London? Thus, upon inspection, it is noted that the value for La Plata has been inflated due to the initial encoding of the graph from open street-maps. The initial encoding coded several roundabouts with a large number of nodes (e.g. $14$ at Plaza di Italia) and a large artificial increase in some streets intersections due to the coding of parallel streets. If these two artifacts are removed, the simplified La Plata \wesb lowers to $0.3459$.}
%London:                      0.3808461154405466
%LaPlata:                      0.3970577269125685
%LaPlata (simplify):     0.34590213182880447

\subsection{Additional notes on handling city level data}
The following additional notes regarding the representation and codification of the cities via street-networks were considered:

\begin{itemize}
\tightlist
    \item An alternative representation of street-networks from the urban systems perspective is the 'dual' approach \citep{porta2006network} however for simplicity we consider the more natural standard 'primal' representation in this paper. Furthermore, regions of space in said plane that are connected without crossing a vertex or an edge are referred to as the faces of the graph~\citep{Nishizeki_1988_Planar-graphs_wh} . 
    
    \item To capture the spatial configuration or topology of the street-network, we used the road centre line network rather than the pedestrian sidewalk/pavement network of the city.
\end{itemize}

%%%%%%%%%%%%%%%%%%%%%%%%%%%%%%%%%%%%%%%%%%%%%%%%%%%%%%%%%%%%%%%%%%%%%%%%%%%%%%%%%%%%%
\section{Additional theoretical information}

\paragraph{Chebyshev's Inequality:}  For a distribution with a finite mean ($\mu$) and a finite non zero variance  ($\sigma^2$), then for any real number $u>0$:
$$P(|X-\mu| \ge u\sigma) \le \frac{1}{u^2}.$$

%%%%%%%%%%%%%%%%%%%%%%%%%%%%%%%%%%%%%%%%%%%%%%%%%%%%%%%%%%%%%%%%%%%%%%%%%%%%%%%%%%%%%
\section{Additional Algorithmic Details - 
Synthetic Benchmark: Randomised City Network}
\label{sec:algoSyntheticBenchmark}

%\subsection{Synthetic Benchmark: Randomised City Network}

The randomised city network procedure allows us to create a benchmark where we deform a known street network into a randomised form. To keep the randomised form somewhat close to the original graph, the resultant randomised graph needs to fulfil a few conditions. Namely: 
\begin{enumerate}
\tightlist
\item The number of edges and the location of the nodes (junctions) is fixed in order to maintain the overall graph density and junction layout. 
\item Street-networks although embedded in 3D space are still close to  planarity, thus in this model the generated networks are restricted to be planar. 
\item Road segments (edges)  between junctions (nodes) in real cities tend not to be that long unlike on a highway, thus it is enforced that any edges added have a restricted length. 
\item Local road density is maintained in order for the randomised/deformed city to have the same approximate number of roads in each area. 
\end{enumerate}

\noindent
The resulting algorithm as presented in the paper is as follows:

\begin{enumerate}
\tightlist
\item Remove each edge of length less than or equal to 400m in the seed network with probability $p$. % 
\item Replace each removed edge with an edge between the first new randomly selected pair of nodes:
\begin{itemize}
\tightlist
\item which do not already have an edge between them (or is not a self loop).
\item whose distance (computed using haversine) to each other is less than 400m.
\item Are both less than 400m metres from the centre of the respective removed edge (computed as the average longitude and latitude of it's nodes) with distance again computed using haversine. 
\item Maintain planarity if a new edge is placed between them.
\end{itemize}
\end{enumerate}

The computational cost of checking each of the conditions for a replacement pair of nodes can be computationally expensive 
especially as many pairs of nodes will fail. The most expensive of these is the planarity test. Thus to reduce the computational time the following optimisations are made, for the replacement for a given edge: 

\begin{enumerate}
\tightlist
\item Compute all nodes/junctions that fulfil condition (4) i.e. are close enough to the centre of the original edge. 
\item Randomly select a pair of nodes from the restricted set created in (1) 
\item Check if the nodes are equal if so go back to (2) 
\item Check if there is already an edge if so go back to (2) 
\item Check if the distance between them is more than the threshold go back to (2) 
\item Test if adding the edge break planarity, if so go back to (2).
\item As the randomly selected pair of nodes match all of the conditions then use
\end{enumerate}

This is more efficient as we only consider pairs of nodes that meet the distance from the original edge condition, and as the planarity checks are the most expensive we only perform this check if the remaining conditions pass.

The planarity checks have also been optimised by using a crude spatial index to first considering crossing in edges that are close to the candidate edge before checking edges that are far from said edge. It does this using a 2D binning scheme, and first considering bins that are very close to the candidate edge before trying bins that are further way (to control for the rare very long road). Testing edges this way allows us to ``fail early'' avoiding expensive checks while still maintaining the planarity assumptions.

%%%%%%%%%%%%%%%%%%%%%%%%%%%%%%%%%%%%%%%%%%%%%%%%%%%%%%%%%%%%%%%%%%%%%%%%%%%%%%%%%%%%%
\section{Results on additional logistic regression experiments}\label{append.logistic}

The list of variables considered in the binary classification experiment:

\begin{table}[htb!]
    \centering
    \footnotesize
    \begin{tabular}{|c|p{12cm}|}
    \hline
    Variables & Descriptions \\
    \hline
%{\color{red}     Edge 800m } & Number of edges within 800m\\
    Wkh-800-Avg Nodes & Average number of nodes within 800m walkinghoods of a street-network.\\
     log(Nodes) & Log-transformed %Logarithm of the number of total nodes 
     total node count plus two  (common transformation in urban analysis~\citep{hillier2012normalising}). \\
     Meshedness & %Measure the 
     Number of street blocks relative to its maximal number \citet{Cardillo2006}.\\
     Organic & Measure the number of dead-ends and unfinished crossings \citet{Courtat2011}.\\
     Orient & Regularity of street orientation \citet{Boeing2018}.\\
     \wes or \wesb & Proposed \we measure or the bounded alternative.  \\
     \hline
    \end{tabular}
    \caption{Variables used in the binary classification of cities in the UK and France.}
    \label{tab:variables_list}
\end{table}

\subsection{Additional results on the application of the logistic regression for empirical analysis}
\label{appendixlogisticResults_no_confund}
Best subset selection results (Table \ref{tab.logisticResults_no_confund}) according to AIC without considering the control variables log(Nodes) or node800m. It can be seen that among the all four methods, the \we statistics are most consistently being selected in the best performing model by AIC for any number of variables.

\begin{table}[htb!]
\footnotesize
\centering
\begin{tabular}{|c|c|c|c|c|c|c|c|c|c|c|c|c|c|}
\hline
\multicolumn{7}{|c|}{United Kingdom} & \multicolumn{5}{c|}{France} \\ 
\hline
\begin{minipage}{1cm}
\wkh 
\\ Variant
\end{minipage}
&
\begin{minipage}{1.2cm}
Number \\ of \\ Variables 
\end{minipage}
& 
\rotatebox[origin=c]{90}{Meshedness}
&
\rotatebox[origin=c]{90}{Organic}
&
\rotatebox[origin=c]{90}{Orient}
&
\rotatebox[origin=c]{90}{\we}
&
AIC
& 
\rotatebox[origin=c]{90}{Meshedness}
&
\rotatebox[origin=c]{90}{Organic}
&
\rotatebox[origin=c]{90}{Orient}
&
\rotatebox[origin=c]{90}{\we}
& 
AIC 
\\ \hline
Non-Bounded & 1  & \xmark & \xmark & \xmark & \cmark & 33.40  & \xmark & \xmark & \xmark & \cmark & 37.65 \\ \hline
Non-Bounded & 2  & \xmark & \cmark & \cmark & \xmark & 29.36  & \cmark & \xmark & \xmark & \cmark & \textbf{25.10} \\ \hline
Non-Bounded & 3  & \cmark & \cmark & \xmark & \cmark & 23.05  & \cmark & \cmark & \xmark & \cmark & 26.50 \\ \hline
Non-Bounded & 4  & \cmark & \cmark & \cmark & \cmark & \textbf{20.60}  & \cmark & \cmark & \cmark & \cmark & 28.08 \\ \hline
\hline
Bounded & 1  & \xmark & \xmark & \xmark & \cmark & 28.30 & \cmark & \xmark & \xmark & \xmark & 38.59 \\ \hline
Bounded & 2  & \xmark & \xmark & \cmark & \cmark & 24.08 & \cmark & \xmark & \xmark & \cmark & \textbf{27.46}  \\ \hline
Bounded & 3  & \cmark & \cmark & \xmark & \cmark & 20.48 & \cmark & \cmark & \xmark & \cmark & 28.56  \\ \hline
Bounded & 4  & \cmark & \cmark & \cmark & \cmark & \textbf{19.45}  & \cmark & \cmark & \cmark & \cmark & 30.18  \\ \hline
\end{tabular}
\caption{Variables selected via best subset selection based on the AIC of the logistic regression for the classification of cities in UK (left) and France (right) between "Planned" and "Less Planned" for each variable set size (i.e. 1, 2, ..., 4). The top panel of the table considers \wes while the bottom section of the table consider \wesb.}
\label{tab.logisticResults_no_confund}
\end{table}

%%%%%%%%%%%%%%%%%%%%%%%%%%%%%%%%%%
\subsection{Conditional entropy results on the application of the logistic regression}
\label{appendixCondEntropy}

An additional entropy measure was considered as part of this work. As the variability in many of the graph counts are a function of the number of edges within a walkinghood, a conditional entropy measure is used with the counts conditioned on the number of edges in the corresponding Walkinghood. 

In order to condition on the number of edges, we use the same binning approach that we use in the bounded case to bin the edge counts in all cases. Again, two variants are presented below, in the first (not-bounded) we use non-binned graphlet counts, and in the bounded version we use binned graphlet counts for both the graphlet in question and the number of edges.  %As this is a variant, that was ultimately not taken forward the software implementation does not return a number in 0-1, (and a natural logarithm is used), however as this is a simple rescaling this does not affect any of the results below. 
%The results are currently not scaled but it could 
%The approach could be 
%bounded to 0-1, using the same approach as used in the unconditional version, as a function of the number of bins. 
This variant is tested on the UK cities dataset using the same regression setup as in the paper, seven variables are used which can be seen in Table~\ref{tab:secondvariablelist}.

%SL and LO check with Andrew when he has time.
%\textcolor{red}{
The results of this experiment can be seen in Table~\ref{tab.logisticResults.extended}. The conditional variant is selected in four of the seven cases in non-Bounded and three of the seven in Bounded. While the unconditional variant is selected in five of the seven cases in non-Bounded and all seven cases in the Bounded. We selected the unconditional variant as the base measure, as it performed more consistent than the conditional one. 
%}

\begin{table}[htb!]
    \centering
    \footnotesize
    \begin{tabular}{|c|p{12.5cm}|}
    \hline
    Variables & Descriptions \\
    \hline
%     'edge800m'& number of edges within 800m\\
     node800m & number of nodes within 800m\\
     lognodes & logarithm of the number of nodes\\
     Meshedness & measure the number of street blocks relative to its maximal number (\citet{Cardillo2006})\\
     Organic& measure the number of dead-ends and unfinished crossings (\citet{Courtat2011})\\
     Orientation & regularity of street orientation (\citet{Boeing2018})\\
     \wes& proposed \we measure \\
     Conditional \wes & proposed conditional \we measure \\         
     \hline
    \end{tabular}
    \caption{Variable lists for expanded experiment with conditional entropy.}
    \label{tab:secondvariablelist}
\end{table}

%For many of the variable sets the Conditional variant is not selected, hence the resulting set is the same as the experiment in the main body. %In both the bounded and non-bounded cases. 
%For $5$ variables or more, the conditional measure selected here performs marginally worse than the measure selected in the original non-bounded case, with an AIC increase of 0.11 ($20.66$ vs  $20.54$), % where the condtional variant replaces the non-conditional variant, and by
%However, in the bounded case, it performs slightly better, achieving an AIC reduction of 0.21 ($19.79$ vs $20.00$).
%} in bounded where it replaces orientation entropy. 

%While this measure clearly does have signal, it is often outperformed by the non-conditional version, with the best performing models (with $4$ variables) in both the bounded and non-bounded case selecting the unconditional variant over this variable.

\begin{table}[htb!]
\footnotesize
\centering
\begin{tabular}{|c|c|c|c|c|c|c|c|c|c|c|c|c|c|c|c|c|c|c|c|}
\hline
Variant
 & \multicolumn{8}{c|}{Non-Bounded} & \multicolumn{8}{c|}{Bounded} \\ 
\hline
\begin{minipage}{0.9cm}
Number \\ of \\ Variables 
\end{minipage}
& 
\rotatebox[origin=c]{90}{Wkh-800-Avg Nodes}
&
\rotatebox[origin=c]{90}{log(Nodes)}
&
\rotatebox[origin=c]{90}{Meshedness}
&
\rotatebox[origin=c]{90}{Organic}
&
\rotatebox[origin=c]{90}{Orientation}
&
\rotatebox[origin=c]{90}{\we}
&
\rotatebox[origin=c]{90}{Conditional \wkh}
&
AIC
& 
\rotatebox[origin=c]{90}{Wkh-800-Avg Nodes}
&
\rotatebox[origin=c]{90}{log(Nodes)}
&
\rotatebox[origin=c]{90}{Meshedness}
&
\rotatebox[origin=c]{90}{Organic}
&
\rotatebox[origin=c]{90}{Orientation}
&
\rotatebox[origin=c]{90}{\hspace{0.5mm} \we \hspace{0.5mm}}
&
\rotatebox[origin=c]{90}{Conditional \wkh}
& 
AIC 
\\ \hline
 1  & \xmark  & \xmark & \xmark & \xmark & \xmark & \xmark & \cmark & 33.4  & \xmark & \xmark & \xmark & \xmark & \xmark & \cmark & \xmark &  28.3 \\ \hline
 2  & \cmark  & \xmark & \xmark & \xmark & \xmark & \cmark & \xmark & 23.67  & \cmark & \xmark & \xmark & \xmark & \xmark & \cmark &  \xmark & {21.03 } \\ \hline
 3  & \cmark  & \xmark & \cmark & \xmark & \xmark & \cmark & \xmark & 22.58  & \xmark & \cmark & \cmark & \xmark & \xmark & \cmark &  \xmark & 19.96 \\ \hline
 4  & \cmark  & \xmark & \cmark & \cmark & \xmark & \cmark & \xmark & 19.7  & \cmark & \xmark & \cmark & \cmark & \xmark & \cmark &  \xmark & {\bf 18.75} \\ \hline
 5  & \xmark  & \cmark & \cmark & \cmark & \cmark & \xmark & \cmark & {\bf 18.55}   & \xmark & \cmark & \cmark & \cmark & \xmark & \cmark & \cmark & 19.91 \\ \hline
 6  & \cmark  & \cmark & \cmark & \cmark & \xmark & \cmark & \cmark & 21.84 & \cmark & \cmark & \cmark & \cmark  & \xmark & \cmark & \cmark & 21.19 \\ \hline
 7  & \cmark  & \cmark & \cmark & \cmark & \cmark & \cmark & \cmark & NaN  & \cmark & \cmark & \cmark & \cmark & \cmark & \cmark & \cmark & NaN \\ \hline
\end{tabular}
\caption{Variables selected via best subset selection based on the AIC of the logistic regression for the classification of cities in UK between ``Planned'' and ``Less Planned'' for each variable set size including a conditional entropy measure for \wes (i.e. 1, 2, ..., 7). %Note that in addition to the \we statistics and previous street-network characterisation statistics, two additional  control variables are used, i.e. Wkh-800-Avg Nodes and log(Nodes). 
The left panel of the table considers \wes while the right section of the table consider \wesb.}
\label{tab.logisticResults.extended}
\end{table}

\end{document}